\documentclass[onecolumn,11pt]{IEEEtran}
\usepackage{indentfirst,color}
\usepackage{amssymb}
\usepackage{color}
\usepackage{amsmath}
\usepackage{ulem}
\usepackage{cite}

\usepackage{tikz}
\usepackage{arydshln}
\usepackage{multirow}
\usepackage{graphicx}
\usepackage{threeparttable}

\newtheorem{Theorem}{Theorem}
\newtheorem{Lemma}{Lemma}
\newtheorem{Definition}{\bf Definition}

\newtheorem{Construction}{\bf Construction}
\newtheorem{Example}{Example}
\newtheorem{Remark}{Remark}

\newtheorem{Corollary}{Corollary}

\newcommand{\F}{\mathbb{F}}
\newcommand{\Z}{\mathbb{Z}}

\begin{document}

\title{Lifting Constructions for Optimal Wide-Gap Frequency-Hopping Sequence Sets via Correlation--Gap Decoupling}

\author{Xiaoyan Chen, Cuiling Fan, Yang Yang, Zhengchun Zhou

\thanks{Xiaoyan Chen, Cuiling Fan, and Yang Yang are with the School of Mathematics, Southwest Jiaotong University, Chengdu, 610031, China (e-mail: xiaoyan2021chen@163.com; fcl@swjtu.edu.cn; yang\_data@swjtu.edu.cn).}
\thanks{Zhengchun Zhou is with the School of Information Science and Technology, Southwest Jiaotong University, Chengdu, 610031, China (e-mail: zzc@swjtu.edu.cn).}
}

\maketitle

\begin{abstract}
Multiple-access interference (MAI) and follower jamming (FJ) are two major
challenges in frequency-hopping multiple-access (FHMA) systems. Mitigating
both effects motivates the design of frequency-hopping sequence (FHS) sets
with low Hamming correlation and sufficiently large adjacent frequency gaps.
However, known infinite families of optimal wide-gap frequency-hopping
sequence (WGFHS) sets remain rather limited. Based on the designated direct-product framework of Niu and Xing 
[cf., IEEE-TIT 65:9(2019), 5846-5855], we develop two lifting constructions using structured integer embeddings to establish adjacent-gap guarantees while retaining the inherited Hamming-correlation bounds. The first construction extends existing WGFHS sets, guaranteeing a minimum gap of at least \(ld\) from an initial gap \(d\), where \(l\) is the auxiliary alphabet size. The second  establishes sufficient conditions for converting conventional FHS sets into WGFHS sets. These conditions require the selector to satisfy adjacent auxiliary separation in addition to fiber-injectivity, together with suitable endpoint separation in the initial FHS set. Applying the second construction to
trace-function FHS sets and Shaar--Davies one-coincidence frequency-hopping sequence (OC-FHS) sets, we obtain two infinite families of optimal WGFHS sets with parameters
\[
((p^n-1)^2,p,p^{n+1};p^{n-1},\geq (p-1)/2-1)
\]
and
\[
((p^n-1)^2,p,p^{n+1};p^{n-1},\geq p-1),
\]
respectively, where \(p\geq5\) is prime and \(n\geq2\).
Both families attain the WG--Peng--Fan bound, and every individual sequence attains the WG--Lempel--Greenberger bound. While both families use the same seed set, auxiliary set, and admissible selector, the second employs a digit-permuted integer embedding to obtain a larger guaranteed minimum gap. Finally, the resulting WGFHS sets can serve as seeds for recursive gap amplification, yielding further families with inherited correlation upper bounds and amplified minimum-gap guarantees.
\end{abstract}


\section{Introduction}

Frequency-hopping (FH) spread spectrum techniques \cite{Simon1994} are widely
used in wireless communication systems due to their anti-jamming capability,
low probability of interception, and support for multiple access. In an FH
system, the carrier frequency of each user changes from slot to slot according
to an assigned frequency-hopping sequence (FHS). Collisions between users in
the same frequency slot may cause multiple-access interference (MAI), and hence
FHSs and FHS sets with low Hamming correlation are fundamental objects in the
design of frequency-hopping multiple-access (FHMA) systems.

The construction of FHSs with good Hamming correlation has been extensively
studied. For a single FHS, Lempel and Greenberger established a lower bound on
the maximum out-of-phase Hamming autocorrelation in terms of the sequence
length and alphabet size \cite{LGbound1974}. Peng and Fan later generalized
this bound to FHS sets \cite{PFbound2004}. Since then, many algebraic and
combinatorial constructions of optimal FHSs and FHS sets have been developed,
including those based on finite fields and finite groups
\cite{ChuColbourn2005,DingMoisio2007,DingYin2008,LGbound1974,NiuXingLiu2020,UdayaSiddiqi1998,ZengCai2013,ZhouTang2011},
linear cyclic codes \cite{DingFuji2009,DingYangTang2010,YangTang2011}, and
combinatorial or geometric structures
\cite{Bao2024,FujiMiao2004,GeFuji2006,GeMiao2009}. In addition, several
extension methods have been proposed to generate new optimal FHS sets from
known ones
\cite{BaoJi20161,ChungGong2014,ChungHan2009,NiuXing2019,XuCao2016,ZengCai2012}.

Besides MAI, FH systems may also be affected by follower jamming (FJ). In this
scenario, a jammer detects the current hopping frequency and emits interference
near that frequency, so that a subsequent hop may still be jammed if the two
consecutive frequencies are too close. To mitigate this vulnerability, wide-gap
frequency-hopping sequences (WGFHSs) were introduced by requiring consecutive
frequency symbols to be separated by a prescribed integer gap
\cite{Guan2015,LFYW2019}. Such local separation constraints are also relevant
to other frequency-agile systems, including random frequency and pulse
repetition interval agile signals and related applications
\cite{Long2023,Ye2024,YeWu2025,Maldonado2025}.

The wide-gap requirement brings a new difficulty that is absent from
conventional FHS design. Hamming correlation is a global coincidence constraint,
whereas the wide-gap property is a local transition constraint on adjacent
frequency symbols. These two constraints are different in nature and are not
automatically compatible. Li et al. established the WG--Lempel--Greenberger and
WG--Peng--Fan bounds for WGFHSs and WGFHS sets \cite{LFYW2019}, and later
constructed two infinite families of optimal WGFHSs with respect to the
WG--Lempel--Greenberger bound \cite{WGLi2022}. Wang et al. obtained several
classes of WGFHSs with optimal maximum Hamming correlation \cite{WangFuYang2022}.
More recently, Li et al. derived bounds on the minimum gap of uniform
FHSs and constructed optimal uniform WGFHSs of lengths \(2l\) and \(3l\), where
\(l\) is the alphabet size \cite{LiZeng2025}. Related variants, such as
wide-gap-zone FHSs \cite{WGZShu2024}, multi-timeslot WGFHSs
\cite{Long2023,Ye2024,YeWu2025}, wide-gap low-hit-zone FHSs, and wide-gap
no-hit-zone FHSs
\cite{LiuHong2021,ZengChen2025,ZhengFan2025,ZhouZhang2022}, have also been
investigated. Nevertheless, known optimal WGFHSs and WGFHS sets remain much less abundant than their conventional FHS counterparts. This motivates the development of construction methods that can extend existing WGFHS sets or adapt conventional FHS constructions to the wide-gap setting while maintaining good Hamming-correlation properties.

In this paper, we adapt the designated direct-product framework of Niu and Xing \cite{NiuXing2019} to construct WGFHS sets. The existing framework provides Hamming-correlation control, while structured integer embeddings of the product alphabet, together with suitable selector conditions, are used to establish explicit adjacent-gap guarantees. This approach yields two complementary constructions: one amplifies the minimum gap of existing WGFHS sets, while the other converts conventional FHS sets into WGFHS sets under suitable selector and cyclic boundary conditions.

The main contributions of this paper are summarized as follows.
\begin{itemize}

\item We develop a gap-amplifying construction for existing WGFHS sets. The construction increases the minimum gap from $d$ to at least $ld$, where $l$ is the auxiliary alphabet size, without increasing the maximum Hamming correlation. Under a sufficient parameter condition, the resulting sets attain the WG--Peng--Fan bound or exceed it by at most one. Applications to known WGFHSs also yield optimal sequences with parameters outside the coprime families of \cite{WGLi2022}.

\item We establish sufficient conditions for converting conventional FHS sets into WGFHS sets. In addition to fiber-injectivity, the selector must satisfy an adjacent auxiliary separation condition, while suitable endpoint conditions ensure sufficient separation at block boundaries. These conditions guarantee the wide-gap property without increasing the maximum Hamming correlation of the initial FHS set.

\item By applying the conversion construction to trace-function FHS sets and
  Shaar--Davies one-coincidence frequency-hopping sequence (OC-FHS) sets, we obtain two infinite families of optimal WGFHS
  sets with parameters
  \[
  ((p^n-1)^2,\ p,\ p^{n+1};\ p^{n-1},\ \geq (p-1)/2-1)
  \]
  and
  \[
  ((p^n-1)^2,\ p,\ p^{n+1};\ p^{n-1},\ \geq p-1),
  \]
  respectively, where \(p\geq5\) is prime and \(n\geq2\). Both families attain the WG--Peng--Fan bound, and every individual sequence attains the WG--Lempel--Greenberger bound. As summarized in Table \ref{tab:WGFHS_sequence_sets}, unlike the related single-sequence constructions in \cite{WGLi2022} and \cite{LiZeng2025}, these constructions yield optimal WGFHS sets with nontrivial set size $p$. Moreover, the second construction improves the guaranteed minimum gap through a digit permutation without changing the Hamming-correlation parameters. 
  
\item The gap-amplifying construction can be applied recursively to the obtained WGFHS sets, yielding additional families with inherited correlation upper bounds and amplified minimum-gap guarantees.
\end{itemize}

The remainder of this paper is organized as follows. Section II reviews the
basic notation, definitions of FHSs and WGFHSs, and the relevant optimality
criteria. Section III recalls the designated direct-product framework and
explains the role of integer relabeling. Section IV develops the
gap-amplifying framework from existing WGFHS sets. Section V presents the
conversion framework from conventional FHS sets and constructs two infinite
families of optimal WGFHS sets. Section VI discusses the complementarity of the
two frameworks and their recursive application. Section VII concludes the paper.

\section{Preliminaries}

This section collects the notation and basic definitions used throughout the paper.
We first recall frequency-hopping sequences (FHSs), periodic Hamming correlation,
and the classical Lempel--Greenberger and Peng--Fan bounds. We then introduce
wide-gap frequency-hopping sequences (WGFHSs) and their corresponding wide-gap
bounds. Finally, we recall one-coincidence frequency-hopping sequence (OC-FHS) sets, which will serve as the
auxiliary components in the subsequent constructions.

For convenience, we introduce the following notation, which will be used throughout the paper:
\begin{itemize}
  \item $p$ : a prime;
  \item $n>1$ : a positive integer;
  \item $\lceil x\rceil$ : the smallest integer greater than or equal to $x$;
  \item $\lfloor x \rfloor$ : the greatest integer less than or equal to $x$;
  \item $\Z_N$ : the ring of integers modulo $N$, where $N>1$;
  \item $\F_p$ : the finite field with $p$ elements;
  \item $\F_{p^n}$ : the extension field of $\F_p$ with $p^n$ elements;
  \item $\Z_p^n$ : the $n$-dimensional vector space over $\Z_p$;
  \item $\langle x \rangle_y$ : the least nonnegative residue of $x$ modulo $y$;
  \item $\mathrm{Tr}_{p^n/p}(x)=x+x^p+\cdots+x^{p^{n-1}}$ : the trace function from $\F_{p^n}$ to $\F_p$;
    \item $\mathbb N_q=\{0,1,\ldots,q-1\}$ : the set of $q$ consecutive nonnegative integers, where distances between elements are measured over the integers.
\end{itemize}

\subsection{Frequency-Hopping Sequences and Optimality Criteria}

Let $q$ be a positive integer and let $F=\{f_0,f_1,\ldots,f_{q-1}\}$ denote an alphabet of size $q$.
A sequence ${\bf x}=(x(t))_{t=0}^{N-1}$ with entries in $F$ is called a {\it frequency-hopping sequence} (FHS) of length $N$ over $F$.

For two FHSs ${\bf x}=(x(t))_{t=0}^{N-1}$ and ${\bf y}=(y(t))_{t=0}^{N-1}$ over $F$, the {\it periodic Hamming correlation} at shift $\tau$ is defined by
\begin{align*}
H_{{\bf x},{\bf y}}(\tau)
=\sum_{t=0}^{N-1} h\big[x(t),\, y(\langle t+\tau \rangle_N)\big], \quad 0 \le \tau < N,
\end{align*}
where $h[a,b]=1$ if $a=b$ and $0$ otherwise.
When ${\bf x}={\bf y}$, $H_{{\bf x},{\bf y}}(\tau)$ reduces to the {\it Hamming autocorrelation} of ${\bf x}$, denoted by $H_{\bf x}(\tau)$; otherwise, it is referred to as the {\it Hamming cross-correlation}.

The {\it maximum out-of-phase Hamming autocorrelation} of ${\bf x}$ and the {\it maximum Hamming cross-correlation} between ${\bf x}$ and ${\bf y}$ are defined, respectively, as
\begin{align*}
H_a({\bf x}) = \max_{1 \le \tau < N} H_{\bf x}(\tau),\quad
H_c({\bf x},{\bf y}) = \max_{0 \le \tau < N} H_{{\bf x},{\bf y}}(\tau).
\end{align*}

Let ${\mathcal S}$ be a set of $M$ FHSs with length $N$ over $F$. The {\it maximum Hamming autocorrelation}, the {\it maximum Hamming cross-correlation}, and the {\it maximum Hamming correlation} of ${\mathcal S}$ are defined, respectively, as
\begin{align*}
H_a({\mathcal S}) &= \max_{{\bf x} \in {\mathcal S}} H_a({\bf x}),\quad
H_c({\mathcal S}) = \max_{\substack{{\bf x},{\bf y} \in {\mathcal S}\\ {\bf x} \ne {\bf y}}} H_c({\bf x},{\bf y}),\\
H({\mathcal S}) &= \max\{H_a({\mathcal S}),\, H_c({\mathcal S})\}.
\end{align*}

For notational convenience, throughout the remainder of this paper, 
we use $(N,q;\lambda)$ to denote an FHS of length $N$ over an alphabet of size $q$ with maximum Hamming autocorrelation $\lambda$, and $(N,M,q;\lambda)$ to denote a set of $M$ FHSs of length $N$ over an alphabet of size $q$ with maximum Hamming correlation $\lambda$.

The maximum out-of-phase Hamming autocorrelation and the maximum Hamming correlation are fundamental performance metrics for FHSs and FHS sets, respectively. The following classical lower bounds characterize the achievable correlation performance.

\begin{Lemma}[Lempel--Greenberger bound \cite{LGbound1974}]\label{LGboundLemma}
Let $\mathbf{x}$ be an $(N,q;H_a({\bf x}))$ FHS. Then
\begin{align}\label{LGbound}
H_a({\bf x})\geq\left\lceil 
\frac{\big(N-\langle N \rangle_q\big)\big(N+\langle N \rangle_q-q\big)}{q(N-1)}
\right\rceil.
\end{align}
\end{Lemma}

An FHS ${\bf x}$ is said to be {\it optimal} if equality holds in \eqref{LGbound}, and {\it near-optimal} if $H_a({\bf x})$ exceeds the right-hand side of \eqref{LGbound} by exactly $1$.

\begin{Lemma}[Peng--Fan bound \cite{PFbound2004}]\label{PFboundLemma}
Let $\mathcal{S}$ be an $(N,M,q;H({\mathcal S}))$ FHS set. Then
\begin{align}
H({\mathcal S}) \ge 
\left\lceil \frac{(NM-q)N}{(NM-1)q} \right\rceil.\label{PFbound1}
\end{align}
\end{Lemma}

An FHS set ${\mathcal S}$ is said to be {\it optimal}  if equality holds in \eqref{PFbound1}, and {\it near-optimal} if $H({\mathcal S})$ exceeds the right-hand side of \eqref{PFbound1} by exactly $1$.

\subsection{Wide-Gap Frequency-Hopping Sequences and Optimality Criteria}

We next consider a constrained class of FHSs obtained by imposing restrictions on adjacent frequency transitions.
Since adjacent frequency gaps are measured over the integers rather than modulo $q$, we shall use the integer alphabet $\mathbb N_q$ in this setting.
The formal definition is given as follows.

\begin{Definition}
Let ${\bf x}=(x(t))_{t=0}^{N-1}$ be an FHS over $\mathbb N_q$. Its minimum adjacent frequency gap is defined as
\begin{align*}
d_{\bf x}
=
\min_{0\le t\le N-1}
\left\{
\big|x(\langle t+1\rangle_N)-x(t)\big|-1
\right\},
\end{align*}
where the difference is taken over the integers rather than modulo $q$.
If $d_{\bf x}>0$, then ${\bf x}$ is called a {\it wide-gap frequency-hopping sequence} (WGFHS) with minimum gap $d_{\bf x}$.

For a set ${\mathcal S}$ of FHSs over $\mathbb N_q$, define
\begin{align*}
D_{\mathcal S}=\min_{{\bf x}\in{\mathcal S}}d_{\bf x}.
\end{align*}
If $D_{\mathcal S}>0$, then ${\mathcal S}$ is called a {\it WGFHS set} with minimum gap $D_{\mathcal S}$.
\end{Definition}

For notational convenience, throughout the remainder of this paper, 
we use $(N,q;\lambda,d)$ to denote a WGFHS of length $N$ over ${\mathbb N}_q$ with maximum Hamming autocorrelation $\lambda$ and minimum gap $d$. Likewise, we use $(N,M,q;\lambda,D)$ to denote a set of $M$ WGFHSs of length $N$ over ${\mathbb N}_q$ with maximum Hamming correlation $\lambda$ and minimum gap $D$.

The wide-gap constraint restricts adjacent frequency transitions and is mainly introduced to reduce the vulnerability of FH systems to follower jamming. From a combinatorial viewpoint, this additional transition constraint also leads to wide-gap analogues of the classical correlation lower bounds. These bounds depend on the existence of the wide-gap property, rather than on the exact value of the minimum gap.

\begin{Lemma}[WG--Lempel--Greenberger bound \cite{LFYW2019}]\label{WGLGboundLemma}
Let $\mathbf{x}$ be an $(N,q;H_a({\bf x}),d)$ WGFHS. Then
\begin{align}\label{WGLGbound}
H_a({\bf x})\geq\left\lceil 
\frac{\big(N-\langle N \rangle_q\big)\big(N+\langle N \rangle_q-q\big)}{q(N-3)}
\right\rceil.
\end{align}
\end{Lemma}

A WGFHS ${\bf x}$ is said to be {\it optimal} if equality holds in \eqref{WGLGbound}, and {\it near-optimal} if $H_a({\bf x})$ exceeds the right-hand side of \eqref{WGLGbound} by exactly $1$.

\begin{Lemma}[WG--Peng--Fan bound \cite{LFYW2019}]\label{WGPFboundLemma}
Let ${\mathcal S}$ be an $(N,M,q;H(\mathcal S),D)$ WGFHS set. Then
\begin{align}
H({\mathcal S}) \geq \left\lceil \frac{(NM-q)N}{(NM-3)q} \right\rceil \label{WGpengfanbound1}.
\end{align}
\end{Lemma}

A WGFHS set ${\mathcal S}$ is said to be {\it optimal}  if equality holds in \eqref{WGpengfanbound1}, and {\it near-optimal} if $H({\mathcal S})$ exceeds the right-hand side of \eqref{WGpengfanbound1} by exactly $1$.

\begin{Remark}
The wide-gap bounds are at least as strong as their classical counterparts in the sense that they are derived under additional structural constraints.
However, they are not necessarily strictly tighter.
In particular, depending on the parameters $N$ and $q$, the wide-gap bounds may coincide with the classical bounds, and hence no strict improvement is guaranteed in all cases.
\end{Remark}

\subsection{One-Coincidence Frequency-Hopping Sequence Sets}\label{OC-FHS}

In this subsection, we introduce one-coincidence frequency-hopping sequence (OC-FHS) sets, which provide a convenient algebraic framework for constructing long FHSs.

\begin{Definition}
Let ${\mathcal T}$ be a set of $m$ FHSs of length $n$ over an alphabet of size $l$.
Then ${\mathcal T}$ is called a {\it one-coincidence frequency-hopping sequence (OC-FHS) set}, denoted by $(n,m,l)$, if it satisfies
\begin{itemize}
	\item $H_a({\bf x})=0$ for every ${\bf x}\in{\mathcal T}$;
	\item $H_c({\bf x},{\bf y})\leq 1$ for any two distinct ${\bf x},{\bf y}\in{\mathcal T}$.
\end{itemize}
In particular, if $H_{{\bf x},{\bf y}}(0)=0$ for any two distinct ${\bf x},{\bf y}\in{\mathcal T}$, then ${\mathcal T}$ is called an {\it orthogonal OC-FHS set}.
\end{Definition}

OC-FHS sets were systematically discussed in the survey of Shaar and Davies \cite{Shaar1984}, and many subsequent constructions have been obtained by algebraic and combinatorial methods. Table \ref{tab:OCFHSsetsexist} summarizes the OC-FHS parameters that will be used or compared with in this paper. The original parameters in \cite{Shaar1984} are omitted, since they have been covered by later generalized constructions.

\begin{table*}[htbp]
\centering
\tabcolsep=0.16cm
\renewcommand{\arraystretch}{1.35}
\begin{threeparttable}
\caption{Parameters of known OC-FHS sets used in this paper}
\label{tab:OCFHSsetsexist}
\begin{tabular}{|c|c|c|c|c|}
\hline
Length & Alphabet size & Set size & Constraints & Ref. \\
\hline
\(g{p'}^{m-1}\)
&
\({p'}^{m}\)
&
\(Kp'\)
&
\begin{tabular}{c}
\(p'\) is an odd prime; \(m,g,K\in\mathbb Z_{>0}\);\\
\(gK=p'-1\)
\end{tabular}
&
\cite{ChungAhnKim2024}
\\
\hline
\(N_1\)
&
\(N_1'\)
&
\({p'_1}^{\,2}-p'_1\)
&
\begin{tabular}{c}
\(N_1=\prod_{i=2}^{m}p'_i,\quad N_1'=\prod_{i=1}^{m}p'_i\);\\
\(p'_1<p'_2<\cdots<p'_m\) are odd primes
\end{tabular}
&
\cite{ChungAhnKim2024}
\\
\hline
\(N_2\)
&
\(N_2\)
&
\(p_1-1\)
&
\begin{tabular}{c}
\(N_2=\prod_{i=1}^{m}p_i^{c_i}\);\\
\(p_1<p_2<\cdots<p_m\) are primes; \(c_i\in\mathbb Z_{>0}\)
\end{tabular}
&
\cite{CaoGeMiao2006}
\\
\hline
\(p''\)
&
\(p''q''\)
&
\((p''-1)\bigl({q''}^{2}+\lfloor q''/p''\rfloor p''\bigr)\)
&
\begin{tabular}{c}
\(p''\) and \(q''\) are primes;\\
\(p''\leq q''\)
\end{tabular}
&
\cite{ChungLeeJin2026}
\\
\hline
\(N_3\)
&
\(N_3'\)
&
\(q_1\)
&
\begin{tabular}{c}
\(N_3=\prod_{j=1}^{m}(q_j-1),\quad N_3'=\prod_{j=1}^{m}q_j\);\\
\(q_1<q_2<\cdots<q_m\) are prime powers
\end{tabular}
&
\cite{NiuXing2019}
\\
\hline
$e$
&
\(N_2\)
&
$\dfrac{N_2(N_2-1)}{e}$
&
\begin{tabular}{c}
\(N_2=\prod_{i=1}^{m}p_i^{c_i}\);\\
\(p_1<p_2<\cdots<p_m\) are primes; \(c_i\in\mathbb Z_{>0}\);\\
\(e\mid(p_i-1)\) for all \(1\leq i\leq m\)
\end{tabular}
&
\cite{ShaoMiao2024}
\\
\hline
\end{tabular}
\begin{tablenotes}
\footnotesize
\item Here \(m\) is a positive integer. The symbols \(p',p'',q''\) denote
primes, \(q_j\) denotes a prime power, and \(N_1,N_1',N_2,N_3,N_3'\) are
defined in the corresponding rows.
\end{tablenotes}
\end{threeparttable}
\end{table*}

For ordinary Hamming correlation, only equality among alphabet symbols is relevant, and hence the particular representation of the alphabet is immaterial. In contrast, the wide-gap property depends on the integer distances between adjacent frequency symbols. Therefore, whenever WGFHSs are considered, the alphabet will be explicitly represented as a subset of consecutive integers.

\section{A Correlation-Preserving Direct-Product Framework and Integer Relabeling}

In this section, we recall the designated direct-product framework of
Niu and Xing \cite{NiuXing2019}, which provides the correlation-control
mechanism for our constructions. We then explain how an additional integer
relabeling of the product alphabet makes this framework applicable to the
wide-gap setting. The key point is that the direct product controls Hamming
correlation, whereas the integer relabeling controls adjacent frequency gaps.

Let
\begin{align}\label{defU1}
\mathcal{X}
=
\{\mathbf{x}_i=(x_i(j))_{j=0}^{N-1}:\,0\leq i\leq M-1\}
\end{align}
be an $(N,M,q;H(\mathcal{X}))$ FHS set over $\mathbb N_q$.   
For each \(k\in\mathbb N_q\), define the frequency fiber of \(k\) in
\(\mathcal X\) by
\[
\Lambda_k=\{(i,j):x_i(j)=k,\ 0\leq i\leq M-1,\ 0\leq j\leq N-1\}.
\]
Equivalently, \(\Lambda_k\) is the set of all occurrences of the frequency
symbol \(k\) in \(\mathcal X\).
Set
\begin{align*}
\mathrm{m}(\mathcal{X})
=
\max_{k\in\mathbb N_q}|\Lambda_k|.
\end{align*}

Let
\begin{align}\label{defV1}
\mathcal{E}
=
\{\mathbf{e}_r=(e_r(s))_{s=0}^{n-1}:\,0\leq r\leq m-1\}
\end{align}
be an $(n,m,l;H(\mathcal{E}))$ FHS set over $\mathbb N_l$ with
$m\geq \mathrm{m}(\mathcal{X})$. Choose a mapping
\begin{align*}
\varphi:\mathbb Z_M\times\mathbb Z_N\longrightarrow \mathbb Z_m
\end{align*}
such that, for every $k\in\mathbb N_q$, the restriction of $\varphi$ to
$\Lambda_k$ is injective. This fiber-injectivity condition prevents multiple occurrences of the same
frequency symbol in \(\mathcal X\) from being assigned to the same auxiliary
sequence in \(\mathcal E\). 

For each $0\leq i\leq M-1$, define a sequence
\[
\mathbf{u}_i=(u_i(t))_{t=0}^{nN-1}
\]
over the product alphabet $\mathbb N_l\times\mathbb N_q$ by
\begin{align*}
u_i(sN+j)
=
\big(e_{\varphi(i,j)}(s),\,x_i(j)\big),
\end{align*}
where $0\leq s\leq n-1$ and $0\leq j\leq N-1$. Equivalently,
$\mathbf{u}_i$ is obtained by reading row by row the following $n\times N$
array:
\begin{align*}
\begin{pmatrix}
(e_{\varphi(i,0)}(0), x_i(0)) & (e_{\varphi(i,1)}(0), x_i(1)) & \cdots & (e_{\varphi(i,N-1)}(0), x_i(N-1)) \\
(e_{\varphi(i,0)}(1), x_i(0)) & (e_{\varphi(i,1)}(1), x_i(1)) & \cdots & (e_{\varphi(i,N-1)}(1), x_i(N-1)) \\
\vdots & \vdots & \ddots & \vdots \\
(e_{\varphi(i,0)}(n-1), x_i(0)) & (e_{\varphi(i,1)}(n-1), x_i(1)) & \cdots & (e_{\varphi(i,N-1)}(n-1), x_i(N-1))
\end{pmatrix}.
\end{align*}
The resulting FHS set is denoted by
\begin{align}\label{defW1}
\mathcal{U}
=
\{\mathbf{u}_i:\,0\leq i\leq M-1\}.
\end{align}

The following lemma is the correlation-control part of the designated direct-product framework.

\begin{Lemma}[\cite{NiuXing2019}]\label{lemmaniu2019}
Suppose that $\mathcal{E}$ is an OC-FHS set. Then, for any
$\mathbf{u}_i,\mathbf{u}_{i'}\in\mathcal{U}$ and any shift
$\tau=\tau_1N+\tau_2$, where $0\leq \tau_1\leq n-1$ and
$0\leq \tau_2\leq N-1$, the nontrivial Hamming correlation satisfies
\begin{align*}
H_{\mathbf{u}_i,\mathbf{u}_{i'}}(\tau)
\leq
\begin{cases}
0, & i=i',\ \tau_2=0,\\
H_a(\mathcal{X}), & i=i',\ \tau_2\neq 0,\\
H_c(\mathcal{X}), & i\neq i'.
\end{cases}
\end{align*}
Here ``nontrivial'' means that the case $i=i'$ and $\tau=0$ is excluded.
Consequently,
\begin{align*}
H_a(\mathcal{U})\leq H_a(\mathcal{X}),\qquad
H_c(\mathcal{U})\leq H_c(\mathcal{X}),
\end{align*}
and hence $H(\mathcal{U})\leq H(\mathcal{X})$.
\end{Lemma}

In the ordinary FHS setting, the product alphabet
$\mathbb N_l\times\mathbb N_q$ is sufficient, since Hamming correlation depends
only on equality among alphabet symbols. In the wide-gap setting, however,
adjacent frequency gaps must be measured over an integer alphabet. Therefore,
we need to relabel the product alphabet by integers. The following elementary
observation will be used repeatedly.

\begin{Lemma}\label{lemma-bijection-correlation-invariant}
Let $\eta:\mathbb N_l\times\mathbb N_q\rightarrow \mathbb N_{lq}$ be a
bijection. For each $\mathbf{u}_i\in\mathcal{U}$, define
$\mathbf{v}_i=(v_i(t))_{t=0}^{nN-1}$ by
\begin{align*}
v_i(t)=\eta(u_i(t)),\qquad 0\leq t\leq nN-1,
\end{align*}
and let
\[
\mathcal{V}=\{\mathbf{v}_i:\,0\leq i\leq M-1\}.
\]
Then, for any $i,i'$ and any shift $\tau$,
\begin{align*}
H_{\mathbf{v}_i,\mathbf{v}_{i'}}(\tau)
=
H_{\mathbf{u}_i,\mathbf{u}_{i'}}(\tau).
\end{align*}
In particular,
\begin{align*}
H_a(\mathcal{V})=H_a(\mathcal{U}),\qquad
H_c(\mathcal{V})=H_c(\mathcal{U}),\qquad
H(\mathcal{V})=H(\mathcal{U}).
\end{align*}
\end{Lemma}

\begin{IEEEproof}
Since $\eta$ is a bijection, for any two symbols
$(a,b),(a',b')\in\mathbb N_l\times\mathbb N_q$, we have
\[
\eta(a,b)=\eta(a',b')
\quad\Longleftrightarrow\quad
(a,b)=(a',b').
\]
Thus the equality pattern among the symbols of the sequences is unchanged by
$\eta$. Therefore all Hamming correlation values are preserved.
\end{IEEEproof}

In this paper, we use the following two radix-type bijections, i.e.,
bijections induced by positional integer encodings of ordered pairs:
\begin{align*}
\eta_1(a,b)=a+lb,
\end{align*}
and
\begin{align*}
\eta_2(a,b)=qa+b,
\end{align*}
where $a\in\mathbb N_l$ and $b\in\mathbb N_q$.

These two relabelings preserve Hamming correlation by Lemma \ref{lemma-bijection-correlation-invariant}, but their different coordinate orders lead to two complementary WGFHS constructions. Under $\eta_1$, the original frequency symbol $b$ occupies the high-order position, allowing the adjacent gaps of existing WGFHS sets to be amplified (Section IV). Under $\eta_2$, the auxiliary symbol $a$ occupies the high-order position, allowing conventional FHS sets to be converted into WGFHS sets under suitable selector and seed-endpoint conditions (Section V). The resulting WGFHS sets can then serve as seeds for recursive gap amplification (Section VI).

\begin{Remark}
\label{rem:comparison-extension-methods}
The designated direct-product framework recalled in this section, including
its fiber-injectivity requirement and correlation bounds,
is due to Niu and Xing \cite{NiuXing2019}.
The integer embeddings used here are bijective alphabet relabelings, and the invariance of Hamming correlation under such relabelings is an elementary property. However, bijectivity alone does not guarantee positive adjacent gaps.
For example, assigning the labels $0$ and $1$ to two distinct symbols occurring at adjacent time positions preserves all Hamming correlation values but gives zero gap at that transition.
The additional results in Sections IV and V establish gap-amplification guarantees and sufficient wide-gap conversion conditions, respectively. These guarantees do not follow from the existing correlation-preserving framework alone.
\end{Remark}

\section{Gap-Amplifying Construction from WGFHS Sets}

In this section, we develop an extension framework for existing WGFHS sets.
The integer embedding
$\eta_1(a,b)=a+lb$
places the original frequency symbol in the high-order coordinate, thereby
amplifying the existing adjacent gaps while without increasing Hamming correlation.

\subsection{A General Gap-Amplifying Extension Framework}

We first record the elementary gap estimate associated with the integer
relabeling $\eta_1$. This estimate is the mechanism that converts a gap in the
second coordinate into a larger gap in the integer alphabet.

\begin{Lemma}\label{Lemmabj2}
Let $\eta_1:\mathbb N_l\times\mathbb N_q\rightarrow\mathbb N_{lq}$ be defined by
\begin{align}\label{defeta22}
\eta_1(a,b)=a+lb.
\end{align}
Then $\eta_1$ is a bijection. Moreover, for any
$a,a'\in\mathbb N_l$ and $b,b'\in\mathbb N_q$,
\begin{align*}
|\eta_1(a,b)-\eta_1(a',b')|
\geq l|b-b'|-(l-1).
\end{align*}
Consequently, if $|b-b'|\geq d+1$, then
\begin{align*}
|\eta_1(a,b)-\eta_1(a',b')|-1\geq ld.
\end{align*}
\end{Lemma}

\begin{IEEEproof}
The bijectivity of $\eta_1$ follows from the quotient-remainder representation
of integers in $\mathbb N_{lq}$. Indeed, every integer $c\in\mathbb N_{lq}$ can
be uniquely written as $c=a+lb$, where $a\in\mathbb N_l$ and
$b\in\mathbb N_q$.

For the gap estimate, we have
\begin{align*}
|\eta_1(a,b)-\eta_1(a',b')|
&= |(a-a')+l(b-b')|\\
&\geq l|b-b'|-|a-a'|\\
&\geq l|b-b'|-(l-1).
\end{align*}
If $|b-b'|\geq d+1$, then
\[
|\eta_1(a,b)-\eta_1(a',b')|
\geq l(d+1)-(l-1)=ld+1,
\]
which proves the assertion.
\end{IEEEproof}

We now apply $\eta_1$ to the designated direct-product framework. The next
theorem shows that if the initial set already has the wide-gap property, then
the relabeled FHS set has an amplified minimum gap. The Hamming correlation
is not increased because the direct product controls the correlation and
$\eta_1$ is a bijection.

\begin{Theorem}\label{Thmethod1}
Let $\mathcal{U}$ be the FHS set defined in \eqref{defW1}. Suppose that
$\mathcal{X}$ in \eqref{defU1} is a WGFHS set with minimum gap $d$ and
$\mathcal{E}$ in \eqref{defV1} is an OC-FHS set. Construct an FHS set
\begin{align}\label{defineR}
\mathcal{R}=\{\mathbf{r}_i=(r_i(t))_{t=0}^{nN-1}:\,0\leq i\leq M-1\}
\end{align}
over $\mathbb N_{lq}$ by
\begin{align*}
r_i(t):=\eta_1(u_i(t)),\qquad 0\leq t\leq nN-1.
\end{align*}
Then $\mathcal{R}$ is a WGFHS set with minimum gap at least $ld$. Moreover,
\begin{align*}
H_a(\mathcal{R})\leq H_a(\mathcal{X}),\qquad
H_c(\mathcal{R})\leq H_c(\mathcal{X}).
\end{align*}
In particular, $H(\mathcal{R})\leq H(\mathcal{X})$.
\end{Theorem}

\begin{IEEEproof}
We first prove the wide-gap property. Fix $0\leq i\leq M-1$ and
$0\leq t\leq nN-1$. Write
\[
t=t_1N+t_2,\qquad 0\leq t_1\leq n-1,\quad 0\leq t_2\leq N-1.
\]
Set
\[
t_2'=\langle t_2+1\rangle_N,\qquad
t_1'=\left\langle t_1+\left\lfloor\frac{t_2+1}{N}\right\rfloor\right\rangle_n.
\]
Then
\[
\langle t+1\rangle_{nN}=t_1'N+t_2'.
\]
By the definitions of $\mathcal{U}$ and $\mathcal{R}$,
\begin{align*}
&|r_i(\langle t+1\rangle_{nN})-r_i(t)|-1\\
&=
\left|
\eta_1\big(e_{\varphi(i,t_2')}(t_1'),x_i(t_2')\big)
-
\eta_1\big(e_{\varphi(i,t_2)}(t_1),x_i(t_2)\big)
\right|-1.
\end{align*}
Since $\mathcal{X}$ has minimum gap $d$, we have
\[
|x_i(t_2')-x_i(t_2)|\geq d+1.
\]
By Lemma \ref{Lemmabj2},
\[
|r_i(\langle t+1\rangle_{nN})-r_i(t)|-1\geq ld.
\]
Thus $\mathcal{R}$ is a WGFHS set with minimum gap at least $ld$.

It remains to consider the correlation. By Lemma~\ref{lemmaniu2019} and the bijectivity of $\eta_1$, we have
\[
H_a(\mathcal{R})\leq H_a(\mathcal{X}),\qquad
H_c(\mathcal{R})\leq H_c(\mathcal{X}).
\]

The proof is complete.
\end{IEEEproof}

Theorem \ref{Thmethod1} provides a general method for extending existing WGFHS
sets by using OC-FHS sets as auxiliary components. Since the theorem gives
correlation upper bounds, the generic parameters obtained from known WGFHS
families are summarized in Table \ref{tab:WGFHSsetsexist} with the corresponding
correlation upper bounds.

\begin{table*}[htbp]
\centering
\tabcolsep=0.2cm
\renewcommand\arraystretch{1.35}
\begin{threeparttable}
\caption{WGFHS sets obtained by gap-amplifying known WGFHSs}
\label{tab:WGFHSsetsexist}
\begin{tabular}{|c|c|c|c|c|c|c|}
\hline
Length & Alphabet size & Set size & Corr. upp. bound & Min. gap & Constraints & Ref. \\
\hline
$2nq$ &$lq$ &$1$ &$\leq 2$ &$\geq l(d-1)$
&
\begin{tabular}{c}
\(m\geq 2\),\,\(1<d<q/2\),\\
\(\gcd(q,d)=\gcd(q,d+1)=1\)
\end{tabular}
&\cite{WGLi2022} \\
\hline
$3nq$ &$lq$ &$1$ &$\leq 3$ &$\geq l(d-1)$
&\begin{tabular}{c}
    \(m\geq 3\),\,\(1<d<(q-1)/2\),\\
    \(\gcd(q,d)=\gcd(q,d+1)\)\\
   \(=\gcd(q,d+2)=1\)
\end{tabular}
&\cite{WGLi2022} \\
\hline
$2nq$ &$lq$ &$1$ &$\leq 2$ &$\geq l(d_1-1)$
&\begin{tabular}{c}
    \(m\geq 2\),\,\(d_1+d_2<q-d_0+2\),\\
    \(\gcd(q,d_1)=\gcd(q,d_2)\)\\
    \(=\gcd(q,d_2-d_1)=d_0\)
\end{tabular}
&\cite{LiZeng2025} \\
\hline
\end{tabular}
\begin{tablenotes}
\footnotesize
\item- $q$, $d$, $d_0$, $d_1$ and $d_2$ are positive integers.
\item- $(n,m,l)$ denotes the parameters of the auxiliary OC-FHS set.
\end{tablenotes}
\end{threeparttable}
\end{table*}

The following theorem shows that, under a mild compatibility condition on the
length-to-alphabet ratio, the construction preserves optimality or
near-optimality with respect to the WG--Peng--Fan bound.

\begin{Theorem}\label{optimalmethod1}
Suppose that $\mathcal{X}$ in \eqref{defU1} is an optimal WGFHS set with  minimum gap $d$, and
$\mathcal{E}$ in \eqref{defV1} is an OC-FHS set. Then the WGFHS set
$\mathcal{R}$ in \eqref{defineR} attains the WG--Peng--Fan bound or exceeds it by at most one, provided that
\begin{align*}
\frac{nN}{lq}\geq \left\lfloor\frac{N}{q}\right\rfloor.
\end{align*}
\end{Theorem}

\begin{IEEEproof}
Since $\mathcal{X}$ is optimal, then
\begin{align*}
H(\mathcal{X})
=
\left\lceil \frac{(NM-q)N}{(NM-3)q} \right\rceil
=
\left\lceil
\frac{N}{q}-\frac{N(q-3)}{q(NM-3)}
\right\rceil\leq
\left\lfloor\frac{N}{q}\right\rfloor+1,
\end{align*}
where the above inequality  is obtained by $0\leq \frac{N(q-3)}{q(NM-3)}<1$. Therefore by Theorem \ref{Thmethod1}, $H(\mathcal{R})\leq H(\mathcal{X})$.

Let $B(\mathcal{R})$ denote the WG--Peng--Fan lower bound for
$\mathcal{R}$. Since $\mathcal{R}$ has length $nN$, set size $M$, and alphabet
size $lq$, we have
\begin{align*}
B(\mathcal{R})
=
\left\lceil
\frac{(nNM-lq)nN}{(nNM-3)lq}
\right\rceil
=
\left\lceil
\frac{nN}{lq}
-
\frac{nN(lq-3)}{lq(nNM-3)}
\right\rceil.
\end{align*}
As
\[
0\leq
\frac{nN(lq-3)}{lq(nNM-3)}
<1,
\]
we have
\[
B(\mathcal{R})
\in
\left\{
\left\lfloor\frac{nN}{lq}\right\rfloor,\,
\left\lfloor\frac{nN}{lq}\right\rfloor+1
\right\}.
\]
The assumption $\frac{nN}{lq}\geq \left\lfloor\frac{N}{q}\right\rfloor$
implies $\left\lfloor\frac{nN}{lq}\right\rfloor
\geq
\left\lfloor\frac{N}{q}\right\rfloor.$
Therefore,
\[
H(\mathcal{R})
\leq H(\mathcal{X})
\leq
\left\lfloor\frac{N}{q}\right\rfloor+1
\leq
\left\lfloor\frac{nN}{lq}\right\rfloor+1
\leq
B(\mathcal{R})+1.
\]
On the other hand, since $\mathcal{R}$ is a WGFHS set, it satisfies the 
WG--Peng--Fan bound:
\[
H(\mathcal{R})\geq B(\mathcal{R}).
\]
Hence
\[
H(\mathcal{R})\in\{B(\mathcal{R}),\,B(\mathcal{R})+1\}.
\]
Thus \(\mathcal R\) attains the WG--Peng--Fan bound or exceeds it by at most one.
\end{IEEEproof}

\begin{Remark}\label{optimalremark1}
Theorem \ref{optimalmethod1} shows that the extension should not reduce the
normalized length-to-alphabet ratio too much. Indeed, the condition
\[
\frac{nN}{lq}\geq \left\lfloor\frac{N}{q}\right\rfloor
\]
is easier to satisfy when the ratio $n/l$ is large. In many available OC-FHS
families, $n$ is close to $l$, and such choices are particularly suitable for
preserving optimality or near-optimality after the extension.
\end{Remark}

\subsection{New Optimal WGFHSs from Existing WGFHSs}

We now instantiate the gap-amplifying framework by using known optimal WGFHSs
from \cite{WGLi2022} as the initial sequences and an OC-FHS set of
\cite{CaoGeMiao2006} as the auxiliary component. The resulting constructions
produce WGFHSs over larger alphabets and with amplified minimum gaps. We shall
show that, for the parameter ranges considered below, the constructed sequences
remain optimal with respect to the WG--Lempel--Greenberger bound.

To facilitate the constructions, we recall the following known WGFHSs from
\cite{WGLi2022} and an OC-FHS set from \cite{CaoGeMiao2006}.

\begin{Lemma}[\cite{WGLi2022}]\label{WGLi20221}
Let $q$ and $d$ be two positive integers with
$1<d<q/2$ and $\gcd(q,d)=\gcd(q,d+1)=1$. Define two FHSs
$\mathbf{a}_0=(a_0(j))_{j=0}^{q-1}$ and
$\mathbf{a}_1=(a_1(j))_{j=0}^{q-1}$ over $\mathbb N_q$ by
\begin{align*}
a_0(j)=\langle jd\rangle_q,\qquad
a_1(j)=\langle j(d+1)+1\rangle_q.
\end{align*}
Define a sequence $\mathbf{x}$ by concatenating $\mathbf{a}_0$ and
$\mathbf{a}_1$, namely,
\begin{align}\label{LiWGtwo}
\mathbf{x}:=\mathbf{a}_0\| \mathbf{a}_1
=(a_0(0),\ldots,a_0(q-1),a_1(0),\ldots,a_1(q-1)).
\end{align}
Then $\mathbf{x}$ is an optimal WGFHS with parameters $(2q,q;2,d-1)$.
\end{Lemma}

\begin{Lemma}[\cite{WGLi2022}]\label{WGLi20222}
Let $q$ and $d$ be two positive integers with
$1<d<(q-1)/2$ and
\[
\gcd(q,d)=\gcd(q,d+1)=\gcd(q,d+2)=1.
\]
Define three FHSs $\mathbf{a}_0=(a_0(j))_{j=0}^{q-1}$,
$\mathbf{a}_1=(a_1(j))_{j=0}^{q-1}$ and
$\mathbf{a}_2=(a_2(j))_{j=0}^{q-1}$ over $\mathbb N_q$ by
\begin{align*}
a_0(j)=\langle jd\rangle_q,\quad
a_1(j)=\langle j(d+1)+1\rangle_q,\quad
a_2(j)=\langle j(d+2)+2\rangle_q.
\end{align*}
Define a sequence $\mathbf{x}$ by concatenating
$\mathbf{a}_0$, $\mathbf{a}_1$ and $\mathbf{a}_2$, namely,
\begin{align}\label{LiWGthree}
\mathbf{x}:=\mathbf{a}_0\| \mathbf{a}_1\|\mathbf{a}_2
=(a_0(0),\ldots,a_0(q-1),a_1(0),\ldots,a_1(q-1),a_2(0),\ldots,a_2(q-1)).
\end{align}
Then $\mathbf{x}$ is an optimal WGFHS with parameters $(3q,q;3,d-1)$.
\end{Lemma}

\begin{Lemma}[\cite{CaoGeMiao2006}]\label{lenghteqlslot}
Let $l=\prod_{j=1}^{h}p_j^{c_j}$, where each $p_j$ is a prime and each
$c_j$ is a positive integer. Define
\[
m=\min\{p_j:1\leq j\leq h\}-1.
\]
For $0\leq i\leq m-1$, let
$\mathbf{e}_i=(e_i(t))_{t=0}^{l-1}$ be an FHS over $\mathbb N_l$ given by
\begin{align}\label{Geoc2006}
e_i(t):=\langle (i+1)t\rangle_l.
\end{align}
Then
\[
\mathcal{E}=\{\mathbf{e}_i:0\leq i\leq m-1\}
\]
is an OC-FHS set with parameters $(l,m,l)$.
\end{Lemma}

The following corollary gives an explicit optimal WGFHS obtained from the
two-block WGFHS in Lemma \ref{WGLi20221}.

\begin{Corollary}\label{intelLiWGtwo}
Let $q$ and $d$ be positive integers satisfying
\[
1<d<\frac{q-1}{2},\qquad
\gcd(q,d)=\gcd(q,d+1)=1.
\]
Let $\mathbf{x}$ be the $(2q,q;2,d-1)$ WGFHS in \eqref{LiWGtwo}, and let
$\mathcal{E}$ be the $(l,m,l)$ OC-FHS set in \eqref{Geoc2006} with $m\geq 2$.
For $0\leq y\leq 2q-1$, define
\[
\varphi(y)=\left\lfloor\frac{y}{q}\right\rfloor.
\]
Construct an FHS $\mathbf{r}=(r(t))_{t=0}^{2ql-1}$ over $\mathbb N_{lq}$ by
\begin{align*}
r(2qt_1+qt_2+t_3)
=
\eta_1\big(e_{\varphi(qt_2+t_3)}(t_1),\,x(qt_2+t_3)\big),
\end{align*}
where $0\leq t_1\leq l-1$, $0\leq t_2\leq 1$ and
$0\leq t_3\leq q-1$. Then $\mathbf{r}$ is an optimal
$(2ql,ql;2,ld-1)$ WGFHS.
\end{Corollary}

\begin{IEEEproof}
Since $\varphi(qt_2+t_3)=t_2$, the constructed sequence can be written as
\[
r(2qt_1+qt_2+t_3)
=
e_{t_2}(t_1)+l\,a_{t_2}(t_3),
\]
where $0\leq t_1\leq l-1$, $0\leq t_2\leq 1$ and
$0\leq t_3\leq q-1$. 

We first determine the minimum gap. There are three types of adjacent
transitions.

\textbf{Case 1:} $0\leq t_3\leq q-2$.
The auxiliary coordinate is unchanged, and hence
\begin{align*}
|r(t+1)-r(t)|=
l|a_{t_2}(t_3+1)-a_{t_2}(t_3)|\geq ld,
\end{align*}
because $\mathbf{x}$ has minimum gap $d-1$.

\textbf{Case 2:} $t_3=q-1$ and $t_2=0$.
Here the transition is from $\mathbf a_0$ to $\mathbf a_1$. Since
$a_0(q-1)=q-d$ and $a_1(0)=1$, we have
\[
|a_1(0)-a_0(q-1)|=q-d-1.
\]
The assumption $d<(q-1)/2$ implies $q\geq 2d+2$, and hence
$q-d-1\geq d+1$. Therefore,
\begin{align*}
|r(t+1)-r(t)|
&=
|(e_1(t_1)+l a_1(0))-(e_0(t_1)+l a_0(q-1))|\\
&\geq l|a_1(0)-a_0(q-1)|-|e_1(t_1)-e_0(t_1)|\\
&\geq l(q-d-1)-(l-1)\\
&\geq l(d+1)-(l-1)\\
&=ld+1.
\end{align*}

\textbf{Case 3:} $t_3=q-1$ and $t_2=1$.
Here the transition is from the end of $\mathbf a_1$ to the beginning of
$\mathbf a_0$ in the next row. Put $t_1'=\langle t_1+1\rangle_l$. Since
$a_1(q-1)=q-d$ and $a_0(0)=0$, we obtain
\[
|a_0(0)-a_1(q-1)|=q-d.
\]
Again, $q\geq 2d+2$, so $q-d\geq d+2$. Hence
\begin{align*}
|r(\langle t+1\rangle_{2ql})-r(t)|
&=
|(e_0(t_1')+l a_0(0))-(e_1(t_1)+l a_1(q-1))|\\
&\geq l|a_0(0)-a_1(q-1)|-|e_0(t_1')-e_1(t_1)|\\
&\geq l(q-d)-(l-1)\\
&\geq l(d+2)-(l-1)\\
&=l(d+1)+1.
\end{align*}

Thus every adjacent transition has absolute difference at least $ld$. Moreover,
equality is attained at the transition $a_0(0)\to a_0(1)$, since
$a_0(0)=0$ and $a_0(1)=d$. Therefore
\[
|r(1)-r(0)|=ld,
\]
and the minimum gap of $\mathbf r$ is exactly $ld-1$.

It remains to prove optimality. For each $0\leq k\leq q-1$, the symbol $k$
appears once in each of $\mathbf a_0$ and $\mathbf a_1$. Therefore
\(\varphi(y)=\lfloor y/q\rfloor\) is injective on each frequency fiber. By the designated direct-product framework and the
bijectivity of $\eta_1$, we have
\[
H_a(\mathbf r)\leq H_a(\mathbf x)=2.
\]
On the other hand, applying the WG--Lempel--Greenberger bound to a WGFHS of
length $2ql$ over $\mathbb N_{lq}$ gives
\[
H_a(\mathbf r)
\geq
\left\lceil
\frac{(2ql)(ql)}{ql(2ql-3)}
\right\rceil
=2.
\]
Hence $H_a(\mathbf r)=2$, and $\mathbf r$ is optimal.
\end{IEEEproof}

Based on the three-block WGFHS in Lemma \ref{WGLi20222}, we obtain the
following optimal WGFHS.

\begin{Corollary}\label{intelLiWGthree}
Let $q$ and $d$ be positive integers satisfying
\[
1<d<\frac{q-1}{2},\qquad
\gcd(q,d)=\gcd(q,d+1)=\gcd(q,d+2)=1.
\]
Let $\mathbf{x}$ be the $(3q,q;3,d-1)$ WGFHS in \eqref{LiWGthree}, and let
$\mathcal{E}$ be the $(l,m,l)$ OC-FHS set in \eqref{Geoc2006} with $m\geq 3$.
For $0\leq y\leq 3q-1$, define
\[
\varphi(y)=\left\lfloor\frac{y}{q}\right\rfloor.
\]
Construct an FHS $\mathbf{r}=(r(t))_{t=0}^{3ql-1}$ over $\mathbb N_{lq}$ by
\begin{align*}
r(3qt_1+qt_2+t_3)
=
\eta_1\big(e_{\varphi(qt_2+t_3)}(t_1),\,x(qt_2+t_3)\big),
\end{align*}
where $0\leq t_1\leq l-1$, $0\leq t_2\leq 2$ and
$0\leq t_3\leq q-1$. Then $\mathbf{r}$ is an optimal
$(3ql,ql;3,ld-1)$ WGFHS.
\end{Corollary}

\begin{IEEEproof}
Since $\varphi(qt_2+t_3)=t_2$, we have
\[
r(3qt_1+qt_2+t_3)=e_{t_2}(t_1)+l\,a_{t_2}(t_3),
\]
where $0\leq t_1\leq l-1$, $0\leq t_2\leq 2$ and
$0\leq t_3\leq q-1$. 

We first verify the minimum gap. If $0\leq t_3\leq q-2$, then the auxiliary
coordinate is unchanged, and the same argument as in Corollary
\ref{intelLiWGtwo} gives
\[
|r(t+1)-r(t)|\geq ld.
\]

It remains to check the three boundary transitions. For $s=0,1,2$, one has
$a_s(q-1)=q-d.$
The transitions from $\mathbf a_0$ to $\mathbf a_1$, from $\mathbf a_1$ to
$\mathbf a_2$, and from $\mathbf a_2$ to $\mathbf a_0$ have second-coordinate
differences
\[
q-d-1,\qquad q-d-2,\qquad q-d,
\]
respectively. Since $d<(q-1)/2$, we have $q\geq 2d+2$. If $q=2d+2$, then
$\gcd(q,d+1)=d+1>1$, which contradicts the assumption. Hence
$q\geq 2d+3.$
Therefore
\[
q-d-1\geq d+2,\qquad
q-d-2\geq d+1,\qquad
q-d\geq d+3.
\]
In each boundary transition, the auxiliary-coordinate contribution is bounded
in absolute value by $l-1$. Hence each boundary transition has absolute
difference at least
\[
l(d+1)-(l-1)=ld+1.
\]
Thus every adjacent transition has absolute difference at least $ld$.

Moreover, equality is attained at the transition $a_0(0)\to a_0(1)$, since
$a_0(0)=0$ and $a_0(1)=d$. Therefore the minimum gap of $\mathbf r$ is exactly
$ld-1$.

For the correlation, each frequency symbol appears once in each of
$\mathbf a_0,\mathbf a_1$ and $\mathbf a_2$. Thus
\(\varphi(y)=\lfloor y/q\rfloor\) is injective on  each frequency fiber. By the designated direct-product framework and the
bijectivity of $\eta_1$,
\[
H_a(\mathbf r)\leq H_a(\mathbf x)=3.
\]
The WG--Lempel--Greenberger bound for a WGFHS of length $3ql$ over
$\mathbb N_{ql}$ gives
\[
H_a(\mathbf r)
\geq
\left\lceil
\frac{(3ql)(2ql)}{ql(3ql-3)}
\right\rceil
=3.
\]
Hence $H_a(\mathbf r)=3$, and $\mathbf r$ is optimal.
\end{IEEEproof}

\begin{Remark}
 For the sequences in Corollaries \ref{intelLiWGtwo} and
\ref{intelLiWGthree}, the alphabet size is $lq$ and the relevant gap parameter
is $ld$. Hence
\[
\gcd(lq,ld)=l.
\]
When $l>1$, these parameters do not fall into the coprime parameter families
of \cite{WGLi2022}, where the corresponding alphabet size and gap parameter
are required to be coprime. In this sense, the above corollaries provide new
optimal WGFHSs.     
\end{Remark}
 
The following example illustrates the construction in Corollary
\ref{intelLiWGthree}.

\begin{Example}
Let \(q=11\) and \(d=4\). Following Lemma \ref{WGLi20222}, define three
sequences over \(\mathbb N_{11}\) by
\[
a_0(j)=\langle 4j\rangle_{11},\qquad
a_1(j)=\langle 5j+1\rangle_{11},\qquad
a_2(j)=\langle 6j+2\rangle_{11},
\]
where \(0\leq j\leq 10\). Their concatenation gives an optimal \((33,11;3,3)\) WGFHS as
\[
\begin{aligned}
\mathbf{x}
&=\mathbf{a}_0\| \mathbf{a}_1 \| \mathbf{a}_2  \\
&=(0,4,8,1,5,9,2,6,10,3,7,\,
1,6,0,5,10,4,9,3,8,2,7,\,
2,8,3,9,4,10,5,0,6,1,7).
\end{aligned}
\]

For each \(0\leq k\leq 10\), let
\[
\Lambda_k=\{0\leq j\leq 32:\ x(j)=k\}.
\]
Define
\[
\varphi(y)=\left\lfloor\frac{y}{11}\right\rfloor,\qquad 0\leq y\leq 32.
\]
Then \(\varphi\) is injective on each \(\Lambda_k\). From Lemma
\ref{lenghteqlslot}, take the following $(5,4,5)$ OC-FHS set:
\[
\begin{aligned}
\mathcal{E}=\{
&\mathbf{e}_0=(0,1,2,3,4),\quad
\mathbf{e}_1=(0,2,4,1,3),\\
&\mathbf{e}_2=(0,3,1,4,2),\quad
\mathbf{e}_3=(0,4,3,2,1)
\}.
\end{aligned}
\]
Applying the bijection \(\eta_1\) in \eqref{defeta22} and Corollary
\ref{intelLiWGthree}, we obtain a WGFHS \(\mathbf r\) of length \(165\) over
\(\mathbb N_{55}\). Its first several symbols are
\[
0,20,40,5,25,45,10,30,50,15,35,\ldots .
\]
A direct computation gives
$H_a(\mathbf r)=3,~ d_{\mathbf r}=19.$
Thus \(\mathbf r\) is an optimal \((165,55;3,19)\) WGFHS.
\end{Example}

\section{Conversion from FHS Sets to WGFHS Sets}

We next convert conventional FHS sets into WGFHS sets. Unlike the
gap-amplifying construction in the previous section, the initial set here is
not assumed to have any adjacent-gap property. The required wide-gap property
is created by the auxiliary OC-FHS component, which is placed in the
high-order coordinate of the integer embedding.

\subsection{A General Conversion Framework from FHS Sets to WGFHS Sets}

The construction in this subsection follows the designated direct-product
framework in Section III. Let
\[
\mathcal{U}=\{\mathbf{u}_i:\,0\leq i\leq M-1\}
\]
be the product FHS set over $\mathbb N_l\times\mathbb N_q$ obtained from
$\mathcal X$ and $\mathcal E$ as in \eqref{defW1}. To convert the product
alphabet into an integer alphabet, define the bijection
$\eta_2:\mathbb N_l\times\mathbb N_q\longrightarrow \mathbb N_{lq}$
by
\begin{align*}
\eta_2(a,b)=qa+b,
\end{align*}
where $a\in\mathbb N_l$ and $b\in\mathbb N_q$. Using $\eta_2$, we construct an FHS set
\begin{align}\label{defineS}
\mathcal{S}
=
\{\mathbf{s}_i=(s_i(t))_{t=0}^{nN-1}:\,0\leq i\leq M-1\}
\end{align}
over $\mathbb N_{lq}$ by
\begin{align*}
s_i(t)=\eta_2(u_i(t)),\qquad 0\leq t\leq nN-1.
\end{align*}

To analyze the wide-gap property of $\mathcal S$, we introduce two quantities.
The first one measures the cyclic end-to-start separation in the initial FHS
set $\mathcal X$:
\begin{align}\label{gapd1}
d
=
\min_{0\leq i\leq M-1}
\left\{
|x_i(0)-x_i(N-1)|,\,
q-|x_i(0)-x_i(N-1)|
\right\}
-1.
\end{align}
The second one measures the separation between adjacent columns contributed by
the auxiliary component and the selector $\varphi$:
\begin{align}\label{delta-oc1}
\delta
=
\min_{\substack{0\leq i\leq M-1\\0\leq j\leq N-2\\0\leq y\leq n-1}}
\left|
e_{\varphi(i,j)}(y)-e_{\varphi(i,j+1)}(y)
\right|.
\end{align}

The following elementary estimate will be used to handle the boundary transition
from the last column to the first column.

\begin{Lemma}\label{integer-boundary-lemma}
Let $q\geq2$, $c\in\mathbb Z$, and $r\in\mathbb Z$ with $|r|\leq q-1$.
Then
\begin{align*}
|qc+r|\geq \min\{|r|,q-|r|\}.
\end{align*}
\end{Lemma}

\begin{IEEEproof}
If $c=0$, then $|qc+r|=|r|$. If $c\neq0$, then
$|qc+r|\geq q-|r|.$
Combining the two cases gives the desired inequality.
\end{IEEEproof}

The next theorem gives a sufficient condition under which the integer-labeled
product set is a WGFHS set.

\begin{Theorem}\label{Thmethod2}
Let $\mathcal X$ and $\mathcal U$ be the FHS sets defined in
\eqref{defU1} and \eqref{defW1}, respectively. Suppose that
$\mathcal E$ in \eqref{defV1} is an OC-FHS set. Let $d$ and $\delta$ be
defined by \eqref{gapd1} and \eqref{delta-oc1}. If $d\geq1$ and
$\delta\geq2$, then the FHS set $\mathcal S$ defined in \eqref{defineS}
is a WGFHS set with minimum gap at least $d$. Moreover,
\[
H_a(\mathcal S)\leq H_a(\mathcal X),\qquad
H_c(\mathcal S)\leq H_c(\mathcal X).
\]
In particular, $H(\mathcal S)\leq H(\mathcal X)$.
\end{Theorem}

\begin{IEEEproof}
Fix $0\leq i\leq M-1$ and $0\leq t\leq nN-1$. Write
\[
t=t_1N+t_2,\qquad 0\leq t_1\leq n-1,\quad 0\leq t_2\leq N-1.
\]
Set
\[
t_2'=\langle t_2+1\rangle_N,\qquad
t_1'=
\left\langle t_1+\left\lfloor\frac{t_2+1}{N}\right\rfloor\right\rangle_n.
\]
Then
\[
\langle t+1\rangle_{nN}=t_1'N+t_2'.
\]
By the definition of $\eta_2$,
\begin{align*}
&|s_i(\langle t+1\rangle_{nN})-s_i(t)|\\
&=
\left|
q\big(e_{\varphi(i,t_2')}(t_1')-e_{\varphi(i,t_2)}(t_1)\big)
+
\big(x_i(t_2')-x_i(t_2)\big)
\right|.
\end{align*}

If $0\leq t_2\leq N-2$, then $t_2'=t_2+1$ and $t_1'=t_1$. Hence
\begin{align*}
|s_i(t+1)-s_i(t)|
&\geq
q|e_{\varphi(i,t_2+1)}(t_1)-e_{\varphi(i,t_2)}(t_1)|
-
|x_i(t_2+1)-x_i(t_2)|\\
&\geq q\delta-(q-1)\\
&=(\delta-1)q+1.
\end{align*}
Thus the corresponding adjacent gap is at least $(\delta-1)q$.

If $t_2=N-1$, then $t_2'=0$ and $t_1'=\langle t_1+1\rangle_n$. Put
$r=x_i(0)-x_i(N-1).$
Since $|r|\leq q-1$, Lemma \ref{integer-boundary-lemma} gives
\begin{align*}
|s_i(\langle t+1\rangle_{nN})-s_i(t)|
\geq \min\{|r|,q-|r|\}
\geq d+1
\end{align*}
by the definition of $d$. Hence the corresponding adjacent gap is at least $d$.

Since $d<q$ and $\delta\geq2$, we have
$(\delta-1)q> d$. Therefore every adjacent gap in each $\mathbf{s}_i$ is
at least $d$, and $\mathcal S$ is a WGFHS set with minimum gap at least $d$.

The correlation inequalities follow from Lemma \ref{lemmaniu2019} and the
bijectivity of $\eta_2$, which preserves all equality patterns among symbols.
\end{IEEEproof}

Hence the wide-gap property is reduced to controlling the two quantities
\(d\) and \(\delta\).

The following theorem gives a sufficient optimality criterion.

\begin{Theorem}\label{optimalmethod2}
Let $\mathcal S$ be the FHS set defined in \eqref{defineS}. Suppose that
$\mathcal X$ is optimal with respect to the Peng--Fan bound
\eqref{PFbound1}, and
$\mathcal{E}$ is an OC-FHS set. Assume also that $d\geq1$ and $\delta\geq2$, where $d$ and
$\delta$ are defined in \eqref{gapd1} and \eqref{delta-oc1}. Then
$\mathcal S$ attains the WG--Peng--Fan bound \eqref{WGpengfanbound1} or exceeds it by at most one, provided that
\[
\frac{nN}{lq}\geq \left\lfloor\frac{N}{q}\right\rfloor.
\]
\end{Theorem}
\begin{IEEEproof}
By Theorem \ref{Thmethod2}, the constructed set
\(\mathcal S\) is a WGFHS set with the stated parameters. Moreover, the
designated direct-product construction does not increase the maximum Hamming
correlation, and the bijective integer relabeling preserves all Hamming
correlation values. Therefore
$H(\mathcal S)\le H(\mathcal X).$
Since \(\mathcal X\) is optimal with respect to the Peng--Fan bound, the
comparison between the Peng--Fan bound and the WG--Peng--Fan bound for the new
parameters is exactly the same ceiling calculation as in the proof of Theorem
\ref{optimalmethod1}. Hence \(\mathcal S\) attains the WG--Peng--Fan bound or
exceeds it by at most one.
\end{IEEEproof}

\begin{Remark}
The same length-to-alphabet compatibility interpretation as in
Remark \ref{optimalremark1} applies here.
\end{Remark}

The conversion construction developed above is not restricted to a particular family of initial FHS sets. It can be applied whenever the required auxiliary OC-FHS set, selector, and cyclic endpoint conditions are satisfied. In the following subsection, we give an explicit realization of this construction and obtain two infinite families of optimal WGFHS sets.

\subsection{New Optimal WGFHS Sets from Conventional FHS Sets}

We instantiate the conversion framework using the trace-function FHS set of
Lempel and Greenberger \cite{LGbound1974} as the initial set and the Shaar--Davies OC-FHS set
\cite{Shaar1984} as the auxiliary component. The initial FHS set is recalled below.

\begin{Lemma}[\cite{LGbound1974}]\label{lemmadefU1}
Let $p$ be an odd prime, $n\geq2$ an integer, and let $\alpha$ be a primitive
element of $\F_{p^n}$. Choose $a\in\F_{p^n}$ such that
\[
\mathrm{Tr}_{p^n/p}(a)=0,\qquad
\mathrm{Tr}_{p^n/p}(a\alpha^{-1})=\frac{p-1}{2}.
\]
Define an FHS $\mathbf{x}=(x(j))_{j=0}^{p^n-2}$ over $\F_p$ by
\[
x(j)=\mathrm{Tr}_{p^n/p}(a\alpha^j).
\] 
Identifying $\F_p$ with $\mathbb N_p$, let
\[
\mathrm{supp}_0
=
\left\{
0\leq j\leq \frac{p^n-1}{p-1}-1:\ x(j)=0
\right\}.
\] Then $|\mathrm{supp}_0|=\frac{p^{n-1}-1}{p-1}.$
Construct an FHS set of length $p^n-1$ over $\mathbb N_p$ by
\begin{align}\label{defsetU1}
\mathcal X
=
\{\mathbf{x}_i=\langle\mathbf{x}+i\rangle_p:\ 0\leq i\leq p-1\}.
\end{align}
Then the following hold:
\begin{itemize}
  \item[1)] $H_a(\mathcal X)=p^{n-1}-1$ and
  $H_c(\mathcal X)=p^{n-1}$;
  \item[2)] for any $0\leq i\leq p-1$ and
  $\langle j\rangle_{\frac{p^n-1}{p-1}}\in\mathrm{supp}_0$, one has
  $x_i(j)=i$;
  \item[3)] for any $0\leq i\leq p-1$ and
  $\langle j\rangle_{\frac{p^n-1}{p-1}}
  \in \mathbb Z_{\frac{p^n-1}{p-1}}\setminus\mathrm{supp}_0$, the tuple
  \[
  \left(
  x_i(j),
  x_i\left(j+\frac{p^n-1}{p-1}\right),
  \ldots,
  x_i\left(j+(p-2)\frac{p^n-1}{p-1}\right)
  \right)
  \]
  is a permutation of $\mathbb N_p\setminus\{i\}$.
\end{itemize}
\end{Lemma}

The FHS set in Lemma \ref{lemmadefU1} has a structured symbol distribution 
over the cosets modulo \((p^n-1)/(p-1)\). This distribution will be used to 
construct selectors that are injective on every frequency fiber, which is 
essential for preserving Hamming correlation under the designated direct-product framework.

As the auxiliary component in the direct product, we use the following
Shaar--Davies OC-FHS set.

\begin{Lemma}[\cite{Shaar1984}]\label{ocset1}
Let \(p\) be a prime and \(n\) a positive integer. Choose a primitive
polynomial \(f(c)\in\F_p[c]\) of degree \(n\), and construct
\(\F_{p^n}=\F_p[\alpha]/(f(\alpha))\) with \(f(\alpha)=0\). Define an FHS
\(\mathbf e=(e(j))_{j=0}^{p^n-2}\) over \(\mathbb Z_p^n\) by
\begin{align}\label{xionetoone}
e(j)=\xi(\alpha^j),
\end{align}
where \(\xi:\F_{p^n}\to\mathbb Z_p^n\) is defined by
\[
\xi\!\left(\sum_{r=0}^{n-1}x_r\alpha^{n-1-r}\right)
=(x_0,x_1,\ldots,x_{n-1}).
\] For \(0\le i\le p^n-1\), let
\(\mathbf z_i=(z_0,z_1,\ldots,z_{n-1})\in\mathbb Z_p^n\) be the \(p\)-ary
vector representation of \(i\), namely,
$i=\sum_{r=0}^{n-1}z_rp^{n-1-r}.$
Then
\begin{align}\label{defsetV1}
\mathcal E
=
\{\mathbf e_i=\langle\mathbf e+\mathbf z_i\rangle_p:\ 0\leq i\leq p^n-1\}
\end{align}
is an orthogonal OC-FHS set over \(\mathbb Z_p^n\) with parameters
\((p^n-1,p^n,p^n)\). Moreover, each sequence \(\mathbf e_i\) contains each
alphabet symbol at most once.
\end{Lemma}

The Shaar--Davies OC-FHS set is suitable for the conversion construction
because its length is close to its alphabet size and its vector alphabet admits
a natural \(p\)-ary integer encoding. In particular, for selectors of the form
\[
\varphi(i,t)=i+p\mu(t),
\]
the same least \(p\)-ary digit separates the sequence index, while changes in
\(\mu(t)\) create controlled separation in higher-order digits.

\begin{Example}\label{ex:sd-ocfhs-p3n2}
Let \(p=3\) and \(n=2\). Choose the primitive polynomial
$f(c)=c^2+c+2\in\F_3[c]$,
and construct \(\F_{3^2}=\F_3[\alpha]/(f(\alpha))\), where
\(\alpha^2+\alpha+2=0\). Then
\[
(0,1,\alpha,\alpha^2,\ldots,\alpha^7)
=
(0,1,\alpha,2\alpha+1,2\alpha+2,2,2\alpha,\alpha+2,\alpha+1).
\]
Under the bijection \(\xi(a\alpha+b)=(a,b)\), the base sequence in
\eqref{xionetoone} is
\[
\mathbf e=((0,1),(1,0),(2,1),(2,2),(0,2),(2,0),(1,2),(1,1)).
\]
For \(0\leq i\leq 8\), let \(\mathbf z_i\) be the ternary vector
representation of \(i\) of length \(2\). By \eqref{defsetV1}, define
\[
\mathbf e_i(t)=\left\langle \mathbf e(t)+\mathbf z_i\right\rangle_3,
\qquad 0\leq t\leq7.
\]
Then
\[
\mathcal E=\{\mathbf e_i:0\leq i\leq8\}
\]
is an OC-FHS set with parameters \((8,9,9)\). This example illustrates the
Shaar--Davies auxiliary OC-FHS set used in the subsequent constructions.
\end{Example}

We now introduce selectors satisfying both the injectivity and gap conditions
required in Theorem \ref{Thmethod2}.

Throughout this subsection, \(\mathcal X\) and \(\mathrm{supp}_0\) are those
defined in Lemma \ref{lemmadefU1}.

\begin{Definition}\label{def:admissible-mu}
Put
$L=\frac{p^n-1}{p-1},~ Q=p^{n-1}.$ We identify \(\mathbb Z_L\) with \(\{0,1,\ldots,L-1\}\subseteq
\mathbb Z_{p^n-1}\).
A map
$\mu:\mathbb Z_{p^n-1}\longrightarrow \mathbb Z_Q$
is called {\it admissible} if it satisfies the following conditions:
\begin{itemize}
  \item[1)] the restriction of \(\mu\) to
  \(\mathbb Z_L\setminus\mathrm{supp}_0\) is a bijection onto \(\mathbb Z_Q\),
  and
  $\mu(j+rL)=\mu(j)$
  for every \(j\in\mathbb Z_L\setminus\mathrm{supp}_0\) and
  \(0\leq r\leq p-2\);

  \item[2)] the restriction of \(\mu\) to
  $\bigcup_{r=0}^{p-2}(\mathrm{supp}_0+rL)$
  is injective;
 \item[3)] \(\mu(j)\neq\mu(j+1)\) for every \(0\leq j\leq p^n-3\).
\end{itemize}
We denote by $\Gamma$ the set of all admissible maps, namely,
\[
\Gamma=\{\mu:\mu\text{ is admissible}\}.
\]
\end{Definition}

The next lemma guarantees the existence of  admissible selector-control maps 
necessary in our construction.
\begin{Lemma}\label{Gamma-nonempty}
For every prime \(p\geq 5\) and integer \(n\geq 2\), the set \(\Gamma\) is
nonempty.
\end{Lemma}
\begin{IEEEproof}
See Appendix \ref{app:Gamma-nonempty-proof}.
\end{IEEEproof}

We also use the standard \(p\)-ary encoding
\[
\psi_n(z_0,z_1,\ldots,z_{n-1})
=\sum_{r=0}^{n-1}z_rp^{n-1-r},
\]
which is a bijection from \(\mathbb Z_p^n\) to \(\mathbb N_{p^n}\).

The following observation shows that changing the higher-order part of the
auxiliary index produces a controlled integer separation after the
\(p\)-ary encoding.

\begin{Lemma}\label{digit-separation-psi-n}
Let $0\leq i\leq p-1$ and let $a,b\in\mathbb Z_Q$ with $a\neq b$.
Then, for every $\mathbf v\in\mathbb Z_p^n$,
\[
\left|
\psi_n(\langle\mathbf v+\mathbf z_{i+pa}\rangle_p)
-
\psi_n(\langle\mathbf v+\mathbf z_{i+pb}\rangle_p)
\right|
\geq p.
\]
\end{Lemma}

\begin{IEEEproof}
The integers $i+pa$ and $i+pb$ have the same least $p$-ary digit $i$, while
their higher-order $p$-ary digits are different. After adding the same vector
$\mathbf v$ componentwise modulo $p$, the least digit remains the same in the
two resulting vectors, and at least one higher-order digit remains different.
Under the encoding $\psi_n$, the higher-order digits have weights divisible by
$p$. Hence the two encoded integers differ by a nonzero multiple of $p$, and
their absolute difference is at least $p$.
\end{IEEEproof}

Finally, we record the following ceiling evaluations for the parameters of the
forthcoming constructions.

\begin{Lemma}\label{ceiling-main-parameters}
Let $p\geq5$ be prime and $n\geq2$. Put
\[
N=(p^n-1)^2,\qquad Q=p^{n-1},\qquad q=p^{n+1}.
\]
Then the WG--Lempel--Greenberger bound for a single WGFHS of length $N$ over
$\mathbb N_q$ equals $Q-1$, and the  WG--Peng--Fan bound for a WGFHS set of $p$ FHSs of length $N$ over $\mathbb N_q$ equals $Q$.
\end{Lemma}

\begin{IEEEproof}
See Appendix \ref{app:ceiling-main-parameters-proof}.
\end{IEEEproof}

We are now ready to present the first conversion construction.  

\begin{Construction}\label{Construct1}
Let $p\geq5$ be a prime and $n\geq2$ an integer. Let \(\mathcal X\), \(\mathcal E\) and \(\Gamma\) be as above. Choose $\mu\in\Gamma$.
Define an FHS set
\[
\mathcal S
=
\{\mathbf s_i=(s_i(t))_{t=0}^{(p^n-1)^2-1}:\ 0\leq i\leq p-1\}
\]
over $\mathbb N_{p^{n+1}}$ by
\begin{align*}
s_i(t_1(p^n-1)+t_2)
=
p\,\psi_n(e_{\varphi(i,t_2)}(t_1))+x_i(t_2),
\end{align*}
where
\[
\varphi(i,t_2)=i+p\mu(t_2),
\]
$0\leq t_1\leq p^n-2$ and $0\leq t_2\leq p^n-2$. Here
$\mathbf x_i\in\mathcal X$, $\mathbf e_{\varphi(i,t_2)}\in\mathcal E$, and
$\mathcal X$, $\mathcal E$ are defined in \eqref{defsetU1} and
\eqref{defsetV1}, respectively.
\end{Construction}

\begin{Theorem}\label{ThWGFHSS1}
The FHS set \(\mathcal S\) in Construction \ref{Construct1} is an optimal WGFHS set with parameters
\[
((p^n-1)^2,p,p^{n+1};p^{n-1},\geq (p-1)/2-1).
\]
Moreover, each sequence in \(\mathcal S\) is an optimal WGFHS with parameters
\[
((p^n-1)^2,p^{n+1};p^{n-1}-1,\geq (p-1)/2-1).
\]
\end{Theorem}

\begin{IEEEproof}
Put
$N_0=p^n-1$.
We first relabel the vector alphabet of the Shaar--Davies OC-FHS set. For each
auxiliary sequence \(\mathbf{e}_r\), define
\[
\widetilde e_r(y)=\psi_n(e_r(y)),\qquad 0\leq y\leq N_0-1 .
\]
Since
$\psi_n:\mathbb Z_p^n\longrightarrow \mathbb N_{p^n}$
is a bijection, the relabeled set
\[
\widetilde{\mathcal E}
=
\{\widetilde {\mathbf{e}}_r:0\leq r\leq p^n-1\}
\]
is still an OC-FHS set of length \(N_0\) over 
\(\mathbb N_{p^n}\). Hence the general conversion construction in Theorem
\ref{Thmethod2} can be applied to the initial FHS set \(\mathcal X\) together
with the auxiliary set \(\widetilde{\mathcal E}\).

We first verify the wide-gap parameter. By Lemma \ref{lemmadefU1}, for every
\(0\leq i\leq p-1\),
\[
x_i(0)=i,\qquad
x_i(N_0-1)=\left\langle i+\frac{p-1}{2}\right\rangle_p .
\]
Therefore the cyclic distance between \(x_i(0)\) and \(x_i(N_0-1)\) is
\[
\min\left\{
\left|i-\left\langle i+\frac{p-1}{2}\right\rangle_p\right|,
p-\left|i-\left\langle i+\frac{p-1}{2}\right\rangle_p\right|
\right\}
=
\frac{p-1}{2}.
\]
Thus the endpoint contribution in Theorem \ref{Thmethod2} gives
$d=\frac{p-1}{2}-1$.

Next, let \(0\leq i\leq p-1\), \(0\leq j\leq N_0-2\) and
\(0\leq y\leq N_0-1\). By condition 3) in the definition of \(\Gamma\), we have 
\[
\mu(j)\neq \mu(j+1).
\]
Since
\[
\varphi(i,j)=i+p\mu(j),\qquad
\varphi(i,j+1)=i+p\mu(j+1),
\]
the two auxiliary indices have the same residue modulo \(p\), but different
quotients after division by \(p\). Hence Lemma
\ref{digit-separation-psi-n} implies
\[
\left|
\psi_n(e_{\varphi(i,j)}(y))-
\psi_n(e_{\varphi(i,j+1)}(y))
\right|
\geq p.
\]
Equivalently, for the relabeled auxiliary set \(\widetilde{\mathcal E}\), the
quantity \(\delta\) in \eqref{delta-oc1} satisfies
$\delta\geq p\geq 2$.
It follows from Theorem \ref{Thmethod2} that \(\mathcal S\) is a WGFHS set
with minimum gap at least
$\frac{p-1}{2}-1$.

We next bound the Hamming correlation. It suffices to verify that the selector
$\varphi(i,t)=i+p\mu(t)$
is injective on every frequency fiber
\[
\Lambda_k
=
\{(i,t):x_i(t)=k,\ 0\leq i\leq p-1,\ 0\leq t\leq N_0-1\}.
\]
Suppose that
\[
  (i,t),(i',t')\in \Lambda_k \qquad \mbox{and} \qquad \varphi(i,t)=\varphi(i',t'). 
\]
Reducing $\varphi(i,t)=\varphi(i',t')$ modulo \(p\) gives
$i=i'$.
If \(t=t'\), then the two pairs are identical. Hence assume, for contradiction,
that \(t\neq t'\). Since both pairs lie in \(\Lambda_k\), we have
$x_i(t)=x_i(t')$.

Let
\[
L=\frac{p^n-1}{p-1},\qquad
H=\mathrm{supp}_0,\qquad
H^\ast=\bigcup_{r=0}^{p-2}(H+rL).
\]
We distinguish the possible positions of \(t\) and \(t'\).

First, the mixed case cannot occur. Indeed, if \(t\in H^\ast\), then Lemma
\ref{lemmadefU1} gives
$x_i(t)=i$.
On the other hand, if \(t'\notin H^\ast\), equivalently
\[
\langle t'\rangle_L\in \mathbb Z_L\setminus H,
\]
then Lemma \ref{lemmadefU1} gives
$x_i(t')\in \mathbb N_p\setminus\{i\}$.
Thus \(x_i(t)=x_i(t')\) is impossible. The case \(t\notin H^\ast\) and
\(t'\in H^\ast\) is identical.

Therefore, either both \(t,t'\) lie in \(H^\ast\), or both lie outside
\(H^\ast\). If both \(t,t'\in H^\ast\), then condition 2) in the definition of
\(\Gamma\) implies
$\mu(t)\neq \mu(t')$.
Since \(i=i'\), we obtain
\[
\varphi(i,t)=i+p\mu(t)\neq i+p\mu(t')=\varphi(i,t'),
\]
contradicting \(\varphi(i,t)=\varphi(i,t')\).

It remains to consider the case where \(t,t'\notin H^\ast\). Write
\[
t=j+rL,\qquad t'=j'+r'L,
\]
where
\[
j,j'\in \mathbb Z_L\setminus H,\qquad 0\leq r,r'\leq p-2.
\]
If \(j=j'\), then Lemma \ref{lemmadefU1} implies that
$x_i(j+rL)=x_i(j+r'L)$
can occur only when \(r=r'\). Hence \(t=t'\), contrary to our assumption.
Thus
$j\neq j'$.
By condition 1) in the definition of \(\Gamma\), the values of \(\mu\) on the
complement of \(H^\ast\) are determined by an injective labeling of
\(\mathbb Z_L\setminus H\). Hence
$\mu(t)\neq \mu(t')$.
Since \(i=i'\), we again obtain
$\varphi(i,t)\neq \varphi(i,t')$,
a contradiction.

Consequently, \(t=t'\), and hence \((i,t)=(i',t')\). Therefore \(\varphi\) is injective on each frequency fiber \(\Lambda_k\).

By the designated direct-product framework, together with the bijectivity of
the alphabet relabelings, we obtain
\[
H_a(\mathcal S)\leq p^{n-1}-1,\qquad
H_c(\mathcal S)\leq p^{n-1}.
\]
Thus
$H(\mathcal S)\leq p^{n-1}$.
On the other hand, by Lemma \ref{ceiling-main-parameters}, the
WG--Peng--Fan bound for the parameters of \(\mathcal S\) equals
\(p^{n-1}\). Hence every such WGFHS set satisfies $H(\mathcal S)\geq p^{n-1}$. 
Combining the upper and lower bounds gives
$H(\mathcal S)=p^{n-1}$.
Therefore \(\mathcal S\) is optimal with respect to the WG--Peng--Fan bound.

Finally, for each individual sequence \(\mathbf s_i\), the same correlation
estimate gives
\[
H_a(\mathbf s_i)\leq p^{n-1}-1.
\]
By Lemma \ref{ceiling-main-parameters}, the WG--Lempel--Greenberger bound for
a single sequence with the corresponding length and alphabet size equals
\(p^{n-1}-1\). Hence every such WGFHS 
satisfies
\[H_a(\mathbf s_i)\geq p^{n-1}-1.\]
Consequently,
$H_a(\mathbf s_i)=p^{n-1}-1$
for every \(0\leq i\leq p-1\). Thus each sequence in \(\mathcal S\) is
optimal with respect to the WG--Lempel--Greenberger bound.
\end{IEEEproof}

\subsection{Improving the Minimum Gap by a Digit Permutation}

Construction \ref{Construct1} places the original FHS symbol in the least
significant digit. To obtain a larger guaranteed minimum gap, we use a
different digit ordering. The map $\psi_{n+1}$ below places the original FHS
symbol in the digit of weight $p$, while the last coordinate of the auxiliary
symbol has weight $1$. This digit permutation increases the separation created
by changes in the auxiliary component and improves the guaranteed minimum gap
from $(p-1)/2-1$ to $p-1$.

For $(z_0,\ldots,z_{n-1},z_n)\in\mathbb Z_p^{n+1}$, define
\[
\psi_{n+1}(z_0,\ldots,z_{n-1},z_n)
=
\sum_{r=0}^{n-2}z_rp^{n-r}+z_{n-1}+z_np.
\]
The map $\psi_{n+1}$ is a bijection from $\mathbb Z_p^{n+1}$ to $\mathbb N_{p^{n+1}}$.

The following construction uses the same initial FHS set, auxiliary set 
and admissible map as Construction~\ref{Construct1}, with the
integer embedding replaced by $\psi_{n+1}$.

\begin{Construction}\label{Construct2}
Let \(p\ge 5\) be a prime and \(n\ge 2\) an integer.
With the same \(\mathcal X\), \(\mathcal E\), and \(\Gamma\) as in
Construction \ref{Construct1}, choose \(\mu\in\Gamma\) and define an FHS set
\[
\mathcal G
=
\{\mathbf g_i=(g_i(t))_{t=0}^{(p^n-1)^2-1}:\ 0\leq i\leq p-1\}
\]
over $\mathbb N_{p^{n+1}}$ by
\begin{align*}
g_i(t_1(p^n-1)+t_2)
=
\psi_{n+1}(e_{\varphi(i,t_2)}(t_1),x_i(t_2)),
\end{align*}
where
\[
\varphi(i,t_2)=i+p\mu(t_2),
\]
and $0\leq t_1\leq p^n-2$, $0\leq t_2\leq p^n-2$.
\end{Construction}

\begin{Theorem}\label{ThWGFHSS2}
The FHS set \(\mathcal G\) in Construction \ref{Construct2} is an optimal WGFHS set with parameters
\[
((p^n-1)^2,p,p^{n+1};p^{n-1},\geq p-1).
\]
 Moreover, each sequence in \(\mathcal G\) is an optimal WGFHS with parameters
\[
((p^n-1)^2,p^{n+1};p^{n-1}-1,\geq p-1).
\]
\end{Theorem}

\begin{IEEEproof}
We first prove the wide-gap property. Fix \(0\leq i\leq p-1\) and put
$N_0=p^n-1$.
For \(0\leq t\leq N_0^2-1\), write
\[
t=t_1N_0+t_2,\qquad 0\leq t_1,t_2\leq N_0-1.
\]

For \(\mathbf z=(z_0,\ldots,z_{n-1})\in\mathbb Z_p^n\), define
\[
W(\mathbf z)=\sum_{r=0}^{n-2}z_rp^{n-r}+z_{n-1}.
\]
Then the digit-permuted integer encoding used in Construction
\ref{Construct2} can be written as
\[
\psi_{n+1}(\mathbf z,x)=W(\mathbf z)+px.
\]

First suppose that \(0\leq t_2\leq N_0-2\). Set
\[
u=e_{\varphi(i,t_2+1)}(t_1),
\qquad
v=e_{\varphi(i,t_2)}(t_1).
\]
Then
\[
g_i(t+1)-g_i(t)
=
W(u)-W(v)+p\big(x_i(t_2+1)-x_i(t_2)\big).
\]
By condition 3) in the definition of \(\Gamma\),
$\mu(t_2)\neq \mu(t_2+1)$.
Since
\[
\varphi(i,t_2)=i+p\mu(t_2),
\qquad
\varphi(i,t_2+1)=i+p\mu(t_2+1),
\]
the two auxiliary indices have the same least \(p\)-ary digit \(i\), but
different higher-order \(p\)-ary digits. Equivalently, the corresponding
shift vectors
\[
\mathbf z_{i+p\mu(t_2)}
\quad\text{and}\quad
\mathbf z_{i+p\mu(t_2+1)}
\]
have the same last coordinate and are not equal in their first \(n-1\)
coordinates. The vectors \(u\) and \(v\) are obtained from these two shift
vectors by adding the same vector \(e(t_1)\) componentwise over
\(\mathbb Z_p\). Hence the last coordinates of \(u\) and \(v\) remain equal,
while their first \(n-1\) coordinates are not all equal.

Consequently, under the map \(W\), the difference \(W(u)-W(v)\) is a nonzero
multiple of \(p^2\). Therefore
\[
|W(u)-W(v)|\geq p^2.
\]
Moreover,
\[
|x_i(t_2+1)-x_i(t_2)|\leq p-1.
\]
It follows that
\[
\begin{aligned}
|g_i(t+1)-g_i(t)|
&\geq |W(u)-W(v)|
   -p|x_i(t_2+1)-x_i(t_2)| \\
&\geq p^2-p(p-1) \\
&=p.
\end{aligned}
\]

It remains to handle the boundary transition \(t_2=N_0-1\). Put
\[
u=
\left\langle
e(\langle t_1+1\rangle_{N_0})+\mathbf z_{i+p\mu(0)}
\right\rangle_p,
\qquad
v=
\left\langle
e(t_1)+\mathbf z_{i+p\mu(N_0-1)}
\right\rangle_p .
\]
Then
\[
g_i(\langle t+1\rangle_{N_0^2})-g_i(t)
=
W(u)-W(v)+p\big(x_i(0)-x_i(N_0-1)\big).
\]
By Lemma \ref{lemmadefU1},
\[
x_i(0)=i,\qquad
x_i(N_0-1)=
\left\langle i+\frac{p-1}{2}\right\rangle_p.
\]
Thus
\[
|x_i(0)-x_i(N_0-1)|
\in
\left\{
\frac{p-1}{2},\frac{p+1}{2}
\right\}.
\]

We distinguish two cases. If the first \(n-1\) coordinates of \(u\) and \(v\)
are not all equal, then
\[
W(u)-W(v)=p^2A+(u_{n-1}-v_{n-1})
\]
for some nonzero integer \(A\). Since
$|u_{n-1}-v_{n-1}|\leq p-1$,
we have
\[
|W(u)-W(v)|\geq p^2-(p-1).
\]
Therefore
\[
\begin{aligned}
|g_i(\langle t+1\rangle_{N_0^2})-g_i(t)|
\geq
p^2-(p-1)-p\cdot\frac{p+1}{2}  
=
\frac{(p-1)(p-2)}{2}.
\end{aligned}
\]

If the first \(n-1\) coordinates of \(u\) and \(v\) are all equal, then
$W(u)-W(v)=u_{n-1}-v_{n-1}$,
and hence
$|W(u)-W(v)|\leq p-1$.
Using
\[
|x_i(0)-x_i(N_0-1)|\geq \frac{p-1}{2},
\]
we get
\[
|g_i(\langle t+1\rangle_{N_0^2})-g_i(t)|
\ge p\cdot\frac{p-1}{2}-(p-1)
=
\frac{(p-1)(p-2)}{2}
\ge p,
\]
where the last inequality follows from \(p\ge 5\).
Thus every adjacent transition in each sequence \(\mathbf g_i\) has absolute
difference at least \(p\). Therefore \(\mathcal G\) is a WGFHS set with
minimum gap at least \(p-1\).

By the same argument as in the proof of Theorem \ref{ThWGFHSS1}, the selector
$\varphi(i,t)=i+p\mu(t)$
is injective on each frequency fiber
\[
\Lambda_k=
\{(i,t):x_i(t)=k,\ 0\leq i\leq p-1,\ 0\leq t\leq p^n-2\}.
\]
Since
\[
\psi_{n+1}:\mathbb Z_p^n\times\mathbb Z_p
\longrightarrow \mathbb N_{p^{n+1}}
\]
is a bijection, the integer encoding does not change Hamming correlation.
Hence
\[
H_a(\mathcal G)\leq p^{n-1}-1,\qquad
H_c(\mathcal G)\leq p^{n-1}.
\]
Thus
$H(\mathcal G)\leq p^{n-1}$.
On the other hand, by Lemma \ref{ceiling-main-parameters}, the
WG--Peng--Fan bound for the parameters of \(\mathcal G\) equals
\(p^{n-1}\). Hence every such WGFHS set satisfies $H(\mathcal G)\geq p^{n-1}$. 
Combining the upper and lower bounds yields
$H(\mathcal G)=p^{n-1}$.
Therefore \(\mathcal G\) is optimal with respect to the WG--Peng--Fan bound.

Similarly, for each individual sequence \(\mathbf g_i\), the same correlation
estimate gives
\[
H_a(\mathbf g_i)\leq p^{n-1}-1.
\]
By Lemma \ref{ceiling-main-parameters}, the WG--Lempel--Greenberger bound for
a single sequence with the corresponding length and alphabet size equals
\(p^{n-1}-1\). Hence every WGFHS with these single-sequence parameters
satisfies
\[H_a\geq p^{n-1}-1.\]
Consequently,
$H_a(\mathbf g_i)=p^{n-1}-1$
for every \(0\leq i\leq p-1\). Thus each sequence in \(\mathcal G\) is
optimal with respect to the WG--Lempel--Greenberger bound.
\end{IEEEproof}

The following example illustrates Construction \ref{Construct2}.

\begin{Example}
Let \(p=5\) and \(n=2\). Using the primitive polynomial
$f(c)=c^2+c+2\in\F_5[c]$,
we construct \(\F_{5^2}=\F_5[\alpha]/(f(\alpha))\). By taking
\(a=\alpha^3\) in Lemma \ref{lemmadefU1}, we obtain an FHS set
\(\mathcal X\) with parameters \((24,5,5;5)\). In this case,
$L=\frac{5^2-1}{5-1}=6,~
\mathrm{supp}_0=\{0\}$,
and hence
\[
\bigcup_{r=0}^{p-2}(\mathrm{supp}_0+rL)=\{0,6,12,18\}.
\]

Define \(\mu:\mathbb Z_{24}\to\mathbb Z_5\) by
\[
\mu(j+6r)=j-1,\qquad 1\leq j\leq5,\quad 0\leq r\leq3,
\]
and
\[
(\mu(0),\mu(6),\mu(12),\mu(18))=(4,1,2,3).
\]
It is straightforward to verify that \(\mu\in\Gamma\).

Taking the Shaar--Davies OC-FHS set \(\mathcal E\) in \eqref{defsetV1} with
parameters \((24,25,25)\), and applying Construction \ref{Construct2}, we
obtain an optimal WGFHS set with parameters
$(576,5,125;5,4)$.
\end{Example}

\begin{Remark}\label{rem:general-selector}
Constructions \ref{Construct1} and \ref{Construct2} remain valid if the
selector
$\varphi(i,t)=i+p\mu(t)$
is replaced by
\[
\varphi(i,t)=\pi(i)+p\mu_i(t),
\]
where \(\pi\) is a permutation of \(\mathbb Z_p\) and
\(\mu_i\in\Gamma\) for each \(0\leq i\leq p-1\). Indeed, the residue modulo
\(p\) still separates different sequences, and the defining conditions of
\(\Gamma\) provide the same injectivity and adjacent-separation properties
used in the proofs of Theorems \ref{ThWGFHSS1} and \ref{ThWGFHSS2}.
\end{Remark}

For comparison, Table \ref{tab:WGFHS_sequence_sets} summarizes the parameters
of the new optimal WGFHS sets obtained in this paper and those of related
known constructions. In contrast to the
single-sequence constructions in \cite{WGLi2022}, \cite{LiZeng2025}, Theorems \ref{ThWGFHSS1} and \ref{ThWGFHSS2} produce optimal WGFHS sets with nontrivial set size \(p\). Both proposed families attain the WG--Peng--Fan bound,
and every individual sequence attains the
WG--Lempel--Greenberger bound.

For the trace-function seeds, the required selector and cyclic endpoint conditions are satisfied throughout the stated parameter range. Moreover, both families can use the same seed set, auxiliary set, and admissible selector. The digit-permuted integer embedding in Construction \ref{Construct2} improves the guaranteed minimum-gap lower bound from $(p-3)/2$ to $p-1$ without changing the length, set size, alphabet size, or any Hamming correlation value.

\begin{table}[htbp]
\centering
\tabcolsep=0.2cm
\renewcommand\arraystretch{1.35}
\caption{Comparison of parameters of known and newly constructed optimal WGFHS sets}
\label{tab:WGFHS_sequence_sets}
\begin{threeparttable}
\begin{tabular}{|c|c|c|c|c|c|c|}
\hline
Length & Alphabet size& Set size & Max. corr. & Min. gap & Constraints & Ref. \\
\hline
$2q$ &$q$ &$1$ &$2$ &$d-1$
&\begin{tabular}{c}
\(1<d<q/2\),\\
\(\gcd(q,d)=\gcd(q,d+1)=1\)
\end{tabular}
&\cite{WGLi2022} \\
\hline
$3q$ &$q$ &$1$ &$3$ &$d-1$
&\begin{tabular}{c}
\(1<d<(q-1)/2\),\\
\(\gcd(q,d)=\gcd(q,d+1)\)\\
\(=\gcd(q,d+2)=1\)
\end{tabular} &\cite{WGLi2022} \\
\hline
$2q$ &$q$ &$1$ &$2$ &$d_1-1$
&\begin{tabular}{c}
\(d_1+d_2<q-d_0+2\),\\
\(\gcd(q,d_1)=\gcd(q,d_2)\)\\
\(=\gcd(q,d_2-d_1)=d_0\)
\end{tabular} &\cite{LiZeng2025} \\
\hline
$2ql$ &$ql$ &$1$ &$2$ &$ld-1$
&\begin{tabular}{c}
\(m\geq2\),\, \(1<d<(q-1)/2\),\\
\(\gcd(q,d)=\gcd(q,d+1)=1\)
\end{tabular} &Cor. \ref{intelLiWGtwo} \\
\hline
$3ql$ &$ql$ &$1$ &$3$ &$ld-1$
&\begin{tabular}{c}
\(m\geq3\),\,\(1<d<(q-1)/2\),\\
\(\gcd(q,d)=\gcd(q,d+1)\)\\
\(=\gcd(q,d+2)=1\)
\end{tabular}  &Cor. \ref{intelLiWGthree} \\
\hline
$(p^n-1)^2$ &$p^{n+1}$ &$p$ &$p^{n-1}$
&$\geq \frac{p-1}{2}-1$
&$p\geq5$ is prime and $n\geq2$ &Thm. \ref{ThWGFHSS1} \\
\hline
$(p^n-1)^2$ &$p^{n+1}$ &$p$ &$p^{n-1}$
&$\geq p-1$
&$p\geq5$ is prime and $n\geq2$ &Thm. \ref{ThWGFHSS2}\\
\hline
\end{tabular}
\begin{tablenotes}
\footnotesize
\item- $q$, $d$, $d_0$, $d_1$ and $d_2$ are positive integers.
\item- $l=\prod_{j=1}^{h}p_j^{c_j}$, where each $p_j$ is a prime and each $c_j$ is a positive integer.
\item- $m=\min\{p_j:1\leq j\leq h\}-1$.
\end{tablenotes}
\end{threeparttable}
\end{table}

\begin{Remark}
Let $q=p^{n+1}$, 
$d_{\mathcal S}=(p-1)/2-1$ and $d_{\mathcal G}=p-1$ be the
lower bounds on the minimum gaps established in
Theorems~\ref{ThWGFHSS1} and~\ref{ThWGFHSS2}, respectively.
The corresponding guaranteed gap-to-alphabet ratios are
\[
\frac{d_{\mathcal S}}{q}
=\frac{p-3}{2p^{n+1}},
\qquad
\frac{d_{\mathcal G}}{q}
=\frac{p-1}{p^{n+1}},
\]
both of which tend to zero for fixed $p$ as $n\to\infty$.
At the same time, the length-to-alphabet ratio satisfies
\[
\frac{N}{q}
=p^{n-1}(1-p^{-n})^2\longrightarrow\infty.
\]
Thus, for these families, increasing $n$ yields longer sequences
relative to the alphabet size but smaller guaranteed normalized
gaps. Their optimality with
respect to the WG--Peng--Fan bound concerns Hamming correlation
and does not imply optimality of the minimum gap.

These minimum-gap bounds apply to the specified selectors and integer
embeddings, including the selector variations in
Remark~\ref{rem:general-selector}. They do not by themselves determine the actual minimum gaps, and we
do not claim to optimize over all admissible selectors and integer embeddings.

In applications, the required gap depends on the interference
scenario and the physical frequency allocation. For example,
the model in \cite{ZengChen2025} relates the required gap to
the number of contiguous channels affected by follower jamming.
For equally spaced carriers with spacing $\Delta f$, a
guaranteed gap $d$ ensures a physical separation of at least
$(d+1)\Delta f$ under our definition. This guaranteed separation can meet a prescribed requirement if the
available bandwidth supports the necessary channel spacing. If the span between the lowest and highest carrier frequencies
is fixed at $B$, then $\Delta f=B/(q-1)$, and the guaranteed
physical separation is $(d+1)B/(q-1)$.
For either stated gap bound and fixed $p$, this lower bound
tends to zero as $n\to\infty$. 
Therefore, the practical anti-jamming benefit depends on the resulting physical
separation relative to the interference bandwidth.
\end{Remark}

\section{Recursive Gap Amplification via the Two Complementary Frameworks}

The two frameworks are complementary: the conversion framework in Section V
produces seed WGFHS sets from conventional FHS sets, while the gap-amplifying
framework in Section IV can be applied recursively to these seeds. In each
recursive step, the Hamming correlation is not increased and the guaranteed gap lower bound is multiplied by the alphabet size of the auxiliary OC-FHS set.

To apply Theorem \ref{Thmethod1} recursively, one needs an auxiliary OC-FHS set
whose set size is at least the maximum multiplicity of the seed WGFHS set. We therefore estimate the maximum frequency
multiplicities of the WGFHS sets obtained in Constructions \ref{Construct1}
and \ref{Construct2}.
Both constructions assign integer symbols through bijective relabelings of the same
ordered pair
\[
(e_{\varphi(i,t_2)}(t_1),x_i(t_2)).
\]
Therefore, the maximum frequency multiplicity is the same for
\(\mathcal S\) and \(\mathcal G\). It suffices to compute this quantity for
$\mathcal G$.

\begin{Theorem}\label{numbernewWG}
Let
\[
\mathrm m(\mathcal G)
=
\max_{k\in\mathbb N_{p^{n+1}}}|\Lambda_k|,
\]
where
\[
\Lambda_k
=
\{(i,t):\,g_i(t)=k,\ 0\leq i\leq p-1,\ 0\leq t\leq (p^n-1)^2-1\}.
\]
Then
\[
\mathrm m(\mathcal G)\leq p^n-1.
\]
Consequently, the same bound holds for $\mathcal S$ in Construction
\ref{Construct1}.
\end{Theorem}
\begin{IEEEproof}
Fix a product symbol
$(\mathbf a,b)\in\mathbb Z_p^n\times\mathbb Z_p$.
For each $0\leq j<p^n-1$, the equation
\[
x_i(j)=\langle x(j)+i\rangle_p=b
\]
determines exactly one index $i\in\mathbb Z_p$.
Thus, for every $b\in\mathbb Z_p$, exactly $p^n-1$ pairs $(i,j)$
satisfy $x_i(j)=b$, giving $\mathrm m(\mathcal X)=p^n-1$.

For any pair $(i,j)$ satisfying $x_i(j)=b$, the equation
$e_{\varphi(i,j)}(t)=\mathbf a$ has at most one solution $t$ with
$0\leq t<p^n-1$, since Lemma~\ref{ocset1} ensures that each symbol
occurs at most once in each auxiliary sequence.
Therefore, at most $p^n-1$ triples $(i,t,j)$ satisfy
\[
(e_{\varphi(i,j)}(t),x_i(j))=(\mathbf a,b).
\]
The bijective encodings defining $\mathcal S$ and $\mathcal G$
preserve symbol multiplicities, so $\mathrm m(\mathcal S),\ \mathrm m(\mathcal G)\leq p^n-1$.
\end{IEEEproof}

By Theorem \ref{numbernewWG}, the seed WGFHS sets \(\mathcal S\) and
\(\mathcal G\) satisfy
\[
\mathrm m(\mathcal S),\mathrm m(\mathcal G)\leq p^n-1.
\]
Hence any OC-FHS set with set size at least \(p^n-1\) can serve as the
auxiliary component in Theorem \ref{Thmethod1}. Applying the gap-amplifying
framework to \(\mathcal S\) or \(\mathcal G\) produces recursive WGFHS sets
whose correlation upper bounds are inherited from the seed sets and whose
minimum gaps are amplified by the auxiliary alphabet size.

The corresponding parameter families are listed in Table
\ref{tab:The-extend-WGFHS-sets}. We emphasize that the table records
correlation upper bounds and guaranteed gap lower bounds only. No optimality is
claimed for all recursive families; exact optimality depends on the
WG--Peng--Fan lower bound for the enlarged parameters.

\begin{table}[!ht]
\centering
\tabcolsep=0.2cm
\renewcommand\arraystretch{1.35}
\caption{Recursive WGFHS sets obtained from the seed WGFHS sets}
\label{tab:The-extend-WGFHS-sets}
\begin{threeparttable}
\begin{tabular}{|c|c|c|c|c|c|c|}
\hline
Length & Alphabet size & Set size & Corr. upp. bound & Min. gap & Constraints & OC-FHS source \\
\hline
$(p^n-1)^2g p'^{(m-1)}$
& $p^{n+1}p'^m$
& \multirow{6}{*}{$p$}
& \multirow{6}{*}{$\leq p^{n-1}$}
& $\geq dp'^m$
& $Kp'\geq p^n-1$
& \cite{ChungAhnKim2024}\\
\cline{1-2}\cline{5-7}
$(p^n-1)^2N_1$
& $p^{n+1}N_1'$
& 
& 
& $\geq dN_1'$
& $p_1'^2-p_1'\geq p^n-1$
& \cite{ChungAhnKim2024} \\
\cline{1-2}\cline{5-7}
$(p^n-1)^2 N_2$
& $p^{n+1}N_2$
& 
& 
& $\geq dN_2$
& $p_1-1\geq p^n-1$
& \cite{CaoGeMiao2006} \\
\cline{1-2}\cline{5-7}
$(p^n-1)^2 p''$
& $p^{n+1}p''q''$
& 
& 
& $\geq dp''q''$
& $\begin{aligned}
&(p''-1)\left({q''}^2 +\left\lfloor \frac{q''}{p''}\right\rfloor p''\right)\\
&\geq p^n-1
\end{aligned}$
& \cite{ChungLeeJin2026} \\
\cline{1-2}\cline{5-7}
$(p^n-1)^2N_3$
& $p^{n+1}N_3'$
& 
& 
& $\geq dN_3'$
& $q_1\geq p^n-1$
& \cite{NiuXing2019} \\
\cline{1-2}\cline{5-7}
$(p^n-1)^2e$
& $p^{n+1}N_2$
& 
& 
& $\geq dN_2$
& $\dfrac{N_2(N_2-1)}{e}\geq p^n-1$
& \cite{ShaoMiao2024} \\
\hline
\end{tabular}
\begin{tablenotes}
\footnotesize
\item- $p\geq5$ is prime, $n\geq2$ is an integer, and
$d\in\{\frac{p-1}{2}-1,p-1\}$ is the guaranteed minimum gap of the seed WGFHS set.
\item- The notation and existence conditions for the source OC-FHS sets are
the same as those in Table \ref{tab:OCFHSsetsexist}.
\end{tablenotes}
\end{threeparttable}
\end{table}

\section{Conclusion}

This paper developed two WGFHS lifting constructions based on the designated direct-product framework of Niu and Xing: one that amplifies the minimum gap of existing WGFHS sets and another that converts conventional FHS sets into WGFHS sets under sufficient conditions. The wide-gap guarantees are obtained through structured integer embeddings, together with additional auxiliary separation and seed-endpoint conditions in the conversion construction. Applying the latter to trace-function FHS sets and Shaar--Davies OC-FHS sets, we obtained two infinite families of optimal WGFHS sets of size \(p\), with every constituent sequence also attaining the WG--Lempel--Greenberger bound. In particular, a digit permutation improves the guaranteed minimum-gap lower bound while keeping the seed set, auxiliary set, and selector unchanged.

The resulting optimal WGFHS sets also support recursive gap amplification, yielding further families with inherited correlation upper bounds and amplified minimum-gap guarantees. Nevertheless, the two explicit optimal families have a limitation in their normalized gap guarantees.  For fixed \(p\), the established minimum-gap lower bounds  are independent of \(n\), whereas the alphabet size grows as \(p^{n+1}\). Consequently, the corresponding normalized gap guarantees tend to zero as \(n\) increases. Improving the guaranteed minimum-gap-to-alphabet ratio while retaining Hamming-correlation optimality and a growing length-to-alphabet ratio remains a direction for future research.

\appendices
\begin{appendix}
    
\subsection{Proof of Lemma \ref{Gamma-nonempty}}\label{app:Gamma-nonempty-proof}

Let
$L=\frac{p^n-1}{p-1},~ Q=p^{n-1}$,
and put \(H=\mathrm{supp}_0\subseteq\mathbb Z_L\). Since the trace-zero
subspace of \(\F_{p^n}\) over \(\F_p\) has size \(Q\), the number of its
nonzero elements is \(Q-1\). Moreover, each projective class contains exactly
\(p-1\) nonzero representatives. Hence
$|H|=\frac{Q-1}{p-1}$.
It follows that
\[
|\mathbb Z_L\setminus H|
=
L-|H|
=
\frac{p^n-1}{p-1}-\frac{p^{n-1}-1}{p-1}
=
Q.
\]
Furthermore, the sets \(H+rL\), \(0\leq r\leq p-2\), are disjoint subsets of
\(\{0,1,\ldots,p^n-2\}\), and therefore
\[
\left|
\bigcup_{r=0}^{p-2}(H+rL)
\right|
=
(p-1)|H|
=
Q-1.
\]

Let
\[
C=\mathbb Z_L\setminus H,\qquad
H^\ast=\bigcup_{r=0}^{p-2}(H+rL).
\]
By the choice of the representative trace sequence in Lemma
\ref{lemmadefU1}, we have \(x_0(0)=0\). Hence
$0\in H$,
and consequently
$0\in H^\ast$ .

Choose an arbitrary bijection
\[
\pi:C\longrightarrow \mathbb Z_Q .
\]
For every \(j\in C\) and \(0\leq r\leq p-2\), define
\[
\mu(j+rL)=\pi(j).
\]
This defines \(\mu\) on the complement of \(H^\ast\) in
\(\{0,1,\ldots,p^n-2\}\). Moreover, for each fixed \(r\), the map
\[
j\longmapsto \mu(j+rL),\qquad j\in C,
\]
is a bijection from \(C\) onto \(\mathbb Z_Q\). Thus condition 1) in the
definition of \(\Gamma\) is satisfied. It remains to assign values to the
\(Q-1\) points of \(H^\ast\).

For each \(t\in H^\ast\), let \(F_t\) be the set of already assigned values on
the neighbors \(t-1\) and \(t+1\) that lie outside \(H^\ast\), where only
neighbors in the interval \(\{0,1,\ldots,p^n-2\}\) are considered. Then
$|F_t|\leq 2$
for every \(t\in H^\ast\). Define
\[
A_t=\mathbb Z_Q\setminus F_t .
\]
Thus
$|A_t|\geq Q-2$
for every \(t\in H^\ast\).

We shall use Hall's marriage theorem to assign distinct values to the points
of \(H^\ast\). Since \(0\in H^\ast\) and the adjacency condition in the
definition of \(\Gamma\) is imposed only on pairs \((j,j+1)\) with
\(0\leq j\leq p^n-3\), the point \(0\) has no left neighbor to be considered.
Therefore \(F_0\) contains at most the already assigned value at the right
neighbor \(1\), if this neighbor lies outside \(H^\ast\). Hence
\[
|F_0|\leq 1,\qquad |A_0|\geq Q-1.
\]

We now verify Hall's condition for the family \(\{A_t:t\in H^*\}\).
Let \(T\subseteq H^*\). Since \(|H^*|=Q-1\), the only possible
nontrivial cases are \(1\le |T|\le Q-2\) and \(T=H^*\).

If \(T=\emptyset\), there is nothing to prove. If \(1\le |T|\le Q-2\), then
\[
\left|\bigcup_{t\in T}A_t\right|\ge Q-2\ge |T|.
\]
If \(|T|=Q-1\), then \(T=H^*\). Since \(0\in H^*\), we have
\[
\left|\bigcup_{t\in H^*}A_t\right|
\ge |A_0|\ge Q-1=|H^*|.
\]
Therefore Hall's condition holds.
Hence there exists an injective map
$\nu:H^\ast\longrightarrow \mathbb Z_Q$
such that
$\nu(t)\in A_t$
for every \(t\in H^\ast\).

Now define
\[
\mu(t)=\nu(t),\qquad t\in H^\ast,
\]
and keep the previously defined values of \(\mu\) on the complement of
\(H^\ast\). Since \(\nu\) is injective on \(H^\ast\), condition 2) in the
definition of \(\Gamma\) holds.

It remains to verify condition 3). Let \(0\leq t\leq p^n-3\). We prove that
$\mu(t)\neq \mu(t+1)$.
There are three cases.

First, suppose that both \(t\) and \(t+1\) lie in \(H^\ast\). Since \(\nu\) is injective, then
\[
\mu(t)=\nu(t)\neq \nu(t+1)=\mu(t+1).
\]

Second, suppose that both \(t\) and \(t+1\) lie outside \(H^\ast\). Write
\[
t=j+rL,\qquad t+1=j'+r'L,
\]
where
$j,j'\in C,~0\leq r,r'\leq p-2$.
We claim that \(j\neq j'\). Indeed, if \(j=j'\), then
\[
1=(t+1)-t=(r'-r)L,
\]
which is impossible since \(L>1\). Hence \(j\neq j'\). Since \(\pi\) is
injective on \(C\), we obtain
\[
\mu(t)=\pi(j)\neq \pi(j')=\mu(t+1).
\]

Finally, suppose that exactly one of \(t\) and \(t+1\) lies in \(H^\ast\).
If \(t\in H^\ast\) and \(t+1\notin H^\ast\), then the already assigned value
\(\mu(t+1)\) belongs to \(F_t\). Since
\[
\mu(t)=\nu(t)\in A_t=\mathbb Z_Q\setminus F_t,
\]
we have
$\mu(t)\neq \mu(t+1)$.
The case \(t\notin H^\ast\) and \(t+1\in H^\ast\) is identical, because then
the already assigned value \(\mu(t)\) belongs to \(F_{t+1}\), and
\[
\mu(t+1)=\nu(t+1)\in A_{t+1}
=
\mathbb Z_Q\setminus F_{t+1}.
\]
Thus
$\mu(t)\neq \mu(t+1)$
for every \(0\leq t\leq p^n-3\). Therefore condition 3) holds.

Consequently, the constructed map \(\mu\) satisfies all three conditions in
the definition of \(\Gamma\). Hence \(\mu\in\Gamma\), and so
\[
\Gamma\neq\emptyset .
\]

\subsection{Proof of Lemma \ref{ceiling-main-parameters}}\label{app:ceiling-main-parameters-proof}

Put
\[
A=p^n,\qquad Q=p^{n-1},\qquad N=(A-1)^2,\qquad q=p^{n+1}=pA.
\]
First, since
\[
N\equiv q-2A+1 \pmod q,
\]
we have
\[
\langle N\rangle_q=q-2A+1=p^{n+1}-2p^n+1.
\]
Substituting $N=(A-1)^2$ and $q=pA$ into the WG--Lempel--Greenberger bound
gives
\[
\left\lceil
\frac{(N-\langle N\rangle_q)(N+\langle N\rangle_q-q)}
{q(N-3)}
\right\rceil
=
\left\lceil
Q-1-\frac{2(A-2)(Q-1)}{(A-1)^2-3}
\right\rceil.
\]
Let
\[
\epsilon_1=\frac{2(A-2)(Q-1)}{(A-1)^2-3}.
\]
Clearly $\epsilon_1>0$. Moreover,
\[
(A-1)^2-3-2(A-2)(Q-1)
=
A^2\left(1-\frac{2}{p}\right)+\frac{4A}{p}-6>0
\]
for $p\geq5$ and $n\geq2$. Hence $0<\epsilon_1<1$, and therefore
\[
\left\lceil Q-1-\epsilon_1\right\rceil=Q-1.
\]
Thus the WG--Lempel--Greenberger bound equals $p^{n-1}-1$.

Next, the  WG--Peng--Fan bound for a WGFHS set of $p$ FHSs of length $N$ over $\mathbb N_q$ is
\[
\left\lceil
\frac{(Np-q)N}{(Np-3)q}
\right\rceil.
\]
Substituting $N=(A-1)^2$ and $q=pA$ gives
\[
\left\lceil
\frac{(Np-q)N}{(Np-3)q}
\right\rceil
=
\left\lceil
Q-
\frac{(3A-1)(A-1)^2-3AQ}{pA(A-1)^2-3A}
\right\rceil.
\]
Let
\[
\epsilon_2=
\frac{(3A-1)(A-1)^2-3AQ}{pA(A-1)^2-3A}.
\]
The numerator is positive for $p\geq5$ and $n\geq2$. Furthermore,
\begin{align*}
&\big(pA(A-1)^2-3A\big)
-\big((3A-1)(A-1)^2-3AQ\big)\\
&=(A-1)^2(A(p-3)+1)+3A(Q-1)>0.
\end{align*}
Hence $0<\epsilon_2<1$, and consequently
\[
\left\lceil Q-\epsilon_2\right\rceil=Q.
\]
Therefore the  WG--Peng--Fan bound equals $p^{n-1}$.

\end{appendix}

\typeout{get arXiv to do 4 passes: Label(s) may have changed. Rerun}

\newpage
\begin{thebibliography}{88}

\bibitem{Bao2024}
J. Bao, ``New algebraic and combinatorial constructions for optimal frequency hopping sequence sets,'' \textit{IEEE Trans. Inf. Theory}, vol. 70, no. 11, pp. 8276-8288, Nov. 2024.

\bibitem{BaoJi20161}
J. Bao and L. Ji, ``New families of optimal frequency hopping sequence sets,'' \textit{IEEE Trans. Inf. Theory}, vol. 62, no. 9, pp. 5209-5224, Sep. 2016.

\bibitem{ChungAhnKim2024}
J. H. Chung, D. Ahn, and D. Kim, ``New constructions of one-coincidence sequence sets over integer rings,'' \textit{Mathematics}, vol. 12, no. 21, pp. 3316, Oct. 2024.

\bibitem{ChuColbourn2005}
W. Chu and C. J. Colbourn, ``Optimal frequency-hopping sequences via cyclotomy,'' \textit{IEEE Trans. Inf. Theory}, vol. 51, no. 3, pp. 1139-1141, Mar. 2005.

\bibitem{CaoGeMiao2006}
Z. Cao, G. Ge, and Y. Miao, ``Combinatorial characterizations of one-coincidence frequency-hopping sequences,'' \textit{Des. Codes Cryptogr.}, vol. 41, pp. 177-184, Nov. 2006.

\bibitem{ChungGong2014}
J. H. Chung, G. Gong, and K. Yang, ``New families of optimal frequency-hopping sequences of composite lengths,'' \textit{IEEE Trans. Inf. Theory}, vol. 60, no. 6, pp. 3688-3697, Jun. 2014.

\bibitem{ChungHan2009}
J. H. Chung, Y. K. Han, and K. Yang, ``New classes of optimal frequency-hopping sequences by interleaving techniques,'' \textit{IEEE Trans. Inf. Theory}, vol. 55, no. 12, pp. 5783-5791, Dec. 2009.

\bibitem{ChungLeeJin2026}
J. H. Chung, D. Lee, and D. Jin, ``Optimal one-coincidence sequence sets with a large alphabet and prime length,'' \textit{Mathematics}, vol. 14, no. 2, pp. 214, Jan. 2026.

\bibitem{DingFuji2009}
C. Ding, R. Fuji-Hara, Y. Fujiwara, M. Jimbo, and M. Mishima, ``Sets of frequency hopping sequences: bounds and optimal constructions,'' \textit{IEEE Trans. Inf. Theory}, vol. 55, no. 7, pp. 3297-3304, Jul. 2009.

\bibitem{DingMoisio2007}
C. Ding, M. J. Moisio, and J. Yuan, ``Algebraic constructions of optimal frequency-hopping sequences,'' \textit{IEEE Trans. Inf. Theory}, vol. 53, no. 7, pp. 2606-2610, Jul. 2007.

\bibitem{DingYin2008}
C. Ding and J. Yin, ``Sets of optimal frequency-hopping sequences,'' \textit{IEEE Trans. Inf. Theory}, vol. 54, no. 8, pp. 3741-3745, Aug. 2008.

\bibitem{DingYangTang2010}
C. Ding, Y. Yang, and X. Tang, ``Optimal sets of frequency hopping sequences from linear cyclic codes,'' \textit{IEEE Trans. Inf. Theory}, vol. 56, no. 7, pp. 3605-3612, Jul. 2010.

\bibitem{FujiMiao2004}
R. Fuji-Hara, Y. Miao, and M. Mishima, ``Optimal frequency hopping sequences: a combinatorial approach,'' \textit{IEEE Trans. Inf. Theory}, vol. 50, no. 10, pp. 2408-2420, Oct. 2004.

\bibitem{GeFuji2006}
G. Ge, R. Fuji-Hara, and Y. Miao, ``Further combinatorial constructions for optimal frequency-hopping sequences,'' \textit{J. Comb. Theory Ser. A}, vol. 113, no. 8, pp. 1699-1718, Nov. 2006.

\bibitem{Guan2015}
L. Guan, Z. Li, J. Si, and R. Gao, ``Generation and characteristics analysis of cognitive-based high-performance wide-gap FH sequences,'' \textit{IEEE Trans. Veh. Technol.}, vol. 64, no. 11, pp. 5056-5069, Nov. 2015.

\bibitem{GeMiao2009}
G. Ge, Y. Miao, and Z. Yao, ``Optimal frequency hopping sequences: Auto- and cross-correlation properties,'' \textit{IEEE Trans. Inf. Theory}, vol. 55, no. 2, pp. 867-879, Feb. 2009.

\bibitem{WGLi2022}
P. Li, C. Fan, S. Mesnager, Y. Yang, and Z. Zhou, ``Constructions of optimal uniform wide-gap frequency-hopping sequences,'' \textit{IEEE Trans. Inf. Theory}, vol. 68, no. 1, pp. 692-700, Jan. 2022.

\bibitem{LFYW2019}
P. Li, C. Fan, Y. Yang, and Y. Wang, ``New bounds on wide-gap frequency-hopping sequences,'' \textit{IEEE Commun. Lett.}, vol. 23, no. 6, pp. 1050-1053, Jun. 2019.

\bibitem{LGbound1974}
A. Lempel and H. Greenberger, ``Families of sequences with optimal Hamming-correlation properties,'' \textit{IEEE Trans. Inf. Theory}, vol. 20, no. 1, pp. 90-94, Jan. 1974.

\bibitem{LiuHong2021}
X. Liu, S. Hong, Q. Zeng, and L. Zhou, ``Low-hit-zone wide gap frequency hopping sequence sets with optimal average Hamming correlation,'' \textit{IEEE Access}, vol. 9, pp. 122600-122606, Sep. 2021.

\bibitem{LiZeng2025}
C. Li, C. Li, X. Zeng, and D. Li, ``Constructions of optimal frequency-hopping sequences with controlled minimum gaps,'' \textit{IEEE Trans. Inf. Theory}, vol. 71, no. 8, pp. 6479-6489, Aug. 2025.

\bibitem{Long2023}
X. Long, W. Wu, K. Li, J. Wang, and S. Wu, ``Multi-timeslot wide-gap frequency-hopping RFPA signal and its sidelobe suppression,'' \textit{IEEE Trans. Aerosp. Electron. Syst.}, vol. 59, no. 1, pp. 634-649, Feb. 2023.

\bibitem{Maldonado2025}
D. Maldonado, M. Kaneko, J. A. Fraire, A. Guitton, O. Iova, and H. Rivano, ``Enhancing LR-FHSS scalability through advanced sequence design and demodulator allocation,'' \textit{IEEE Trans. Green Commun. Netw.}, vol. 9, no. 4, pp. 1716-1729, Dec. 2025.

\bibitem{NiuXing2019}
X. Niu and C. Xing, ``New extension constructions of optimal frequency-hopping sequence sets,'' \textit{IEEE Trans. Inf. Theory}, vol. 65, no. 9, pp. 5846-5855, Sep. 2019.

\bibitem{NiuXingLiu2020}
X. Niu, C. Xing, Y. Liu, and L. Zhou, ``A construction of optimal frequency hopping sequence set via combination of multiplicative and additive groups of finite fields,'' \textit{IEEE Trans. Inf. Theory}, vol. 66, no. 8, pp. 5310-5315, Aug. 2020.

\bibitem{PFbound2004}
D. Peng and P. Fan, ``Lower bounds on the Hamming auto- and cross correlations of frequency-hopping sequences,'' \textit{IEEE Trans. Inf. Theory}, vol. 50, no. 9, pp. 2149-2154, Sep. 2004.

\bibitem{Shaar1984}
A. A. Shaar and P. A. Davies, ``A survey of one-coincidence sequences for frequency-hopped spread spectrum systems,'' \textit{IEE Proceedings}, vol. 131, no. 7, pp. 719-724, Dec. 1984.

\bibitem{WGZShu2024}
Q. Shu, H. Liu, X. Liu, Y. Yang, and W. Chen, ``Optimal wide-gap-zone frequency hopping sequences,'' \textit{Adv. Math. Commun.}, vol. 18, no. 5, pp. 1379-1389, Oct. 2024.

\bibitem{ShaoMiao2024}
M. Shao and Y. Miao, ``A construction of optimal one-coincidence frequency-hopping sequences via generalized cyclotomy,'' \textit{Entropy}, vol. 26, no. 11, pp. 935, Oct. 2024.

\bibitem{Simon1994}
M. K. Simon, J. K. Omura, R. A. Scholtz, and B. K. Levitt, 
\textit{Spread Spectrum Communications Handbook}. New York: McGraw-Hill, 2002.

\bibitem{UdayaSiddiqi1998}
P. Udaya and M. U. Siddiqi, 
``Optimal large linear complexity frequency hopping patterns derived from polynomial residue class rings,''
\textit{IEEE Trans. Inf. Theory}, vol. 44, no. 4,
pp. 1492-1503, Jul. 1998.

\bibitem{WangFuYang2022}
C. Wang, X. Fu, W. Yang, F. Fan, and C. Li, ``Sets of wide-gap
frequency-hopping sequence with optimal maximum Hamming correlation,''  \textit{IEEE Access}, vol. 10, pp. 53652-53663, May 2022.

\bibitem{XuCao2016}
S. Xu, X. Cao, and G. Xu, ``Recursive construction of optimal frequency-hopping sequence sets,'' \textit{IET Commun.}, vol. 10, no. 9, pp. 1080-1086, Jun. 2016.

\bibitem{YangTang2011}
Y. Yang, X. Tang, U. Parampalli, and D. Peng, ``New bound on frequency hopping sequence sets and its optimal constructions,'' \textit{IEEE Trans. Inf. Theory}, vol. 57, no. 11, pp. 7605-7613, Nov. 2011.

\bibitem{Ye2024}
H. Ye, W. Wu, X. Long, K. Li, and S. Wu, ``Distant sidelobe suppression for multi-timeslot wide-gap frequency-hopping RFPA radar,'' \textit{IEEE Trans. Aerosp. Electron. Syst.}, vol. 60, no. 4, pp. 4214-4228, Aug. 2024.

\bibitem{YeWu2025}
H. Ye,  W. Wu,  Y. Zhang,  K. Li, and S. Wu, ``Receiving filter design for the distant sidelobe suppression of RMWFPA radar,'' \textit{IEEE Trans. Aerosp. Electron. Syst.}, vol. 61, no. 5, pp. 13333-13347, Oct. 2025.

\bibitem{ZengChen2025}
Q. Zeng, J. Chen, X. Niu, L. Zhou, and X. Liu, ``Optimal no-hit-zone sequences with wide-gap for improved FHMA systems under follower jamming,'' \textit{IEEE Trans. Commun.}, vol. 73, no. 3, pp. 1652-1662, Mar. 2025.

\bibitem{ZengCai2012}
X. Zeng, H. Cai, X. Tang, and Y. Yang, ``A class of optimal frequency hopping sequences with new parameters,'' \textit{IEEE Trans. Inf. Theory}, vol. 58, no. 7, pp. 4899-4907, Jul. 2012.

\bibitem{ZengCai2013}
X. Zeng, H. Cai, X. Tang, and Y. Yang, ``Optimal frequency hopping sequences of odd length,'' \textit{IEEE Trans. Inf. Theory}, vol. 59, no. 5, pp. 3237-3248, May 2013.

\bibitem{ZhengFan2025}
X. Zheng, C. Fan, Z. Zhou, S. Mesnager, and Y. Yang, ``Wide-gap frequency hopping sequences with no-hit-zone: bounds and their optimal constructions,'' \textit{IEEE Trans. Inf. Theory}, vol. 71, no. 5, pp. 3989-3998, May 2025.

\bibitem{ZhouTang2011}
Z. Zhou, X. Tang, D. Peng, and U. Parampalli, ``New constructions for optimal sets of frequency-hopping sequences,'' \textit{IEEE Trans. Inf. Theory}, vol. 57, no. 6, pp. 3831-3840, Jun. 2011.

\bibitem{ZhouZhang2022}
L. Zhou, C. Zhang, Q. Zeng, X. Liu, and H. Wu, ``Optimal low-hit-zone frequency-hopping sequence sets with wide-gap for FHMA systems under follower jamming,'' \textit{IEEE Commun. Lett.}, vol. 26, no. 5, pp. 969-973, May 2022.

\end{thebibliography}
\end{document}